\documentclass[12pt]{article}
\pdfoutput=1
\usepackage{amsfonts}
\usepackage{amsmath}
\usepackage{amssymb}
\usepackage{array}
\usepackage{bigints}
\usepackage{booktabs}
\usepackage{cite}
\usepackage{color}
\usepackage{dsfont}
\usepackage{float}
\usepackage{framed}
\usepackage{graphicx}
\usepackage{tikz}
\usetikzlibrary{arrows.meta,decorations.pathmorphing}
\usepackage{mathrsfs}
\usepackage{multirow}
\usepackage{setspace}
\usepackage{subfig}
\usepackage{titlesec}
\usepackage[dotinlabels]{titletoc}
\usepackage{wrapfig}
\usepackage{young}
\usepackage[vcentermath]{youngtab}

\DeclareUnicodeCharacter{03B3}{\ensuremath{\gamma}}
\DeclareUnicodeCharacter{03C0}{\ensuremath{\pi}}

\usepackage[
      pdfusetitle,
      colorlinks=true,
      linkcolor=blue,
      urlcolor=blue,
      filecolor=black,
      citecolor=red,
      ]{hyperref}

\usepackage[left=2.5cm,right=2.5cm,top=2.5cm,bottom=3cm]{geometry}
\usepackage[skip=\baselineskip]{parskip}
\DeclareFontShape{OT1}{cmr}{mx}{n}%
    {<->cmr10}{}
\newcommand{\mytitlefont}{\fontseries{mx}\selectfont}
\DeclareMathAlphabet{\titlemath}{OT1}{cmr}{mx}{n}

\newcommand {\be} {\begin {equation}}
\newcommand {\ee} {\end {equation}}

\newcommand {\bes} {\begin {equation*}}
\newcommand {\ees} {\end {equation*}}

\usepackage{dsfont, bm}

\newcommand{\beq}{\begin{equation}}
\newcommand{\eeq}{\end{equation}}

\newcommand{\ba}{\begin{align}}
\newcommand{\ea}{\end{align}}

\def\ie{\begin{equation}\begin{aligned}}
\def\fe{\end{aligned}\end{equation}}

\numberwithin{equation}{section}

\def\<{\langle}
\def\>{\rangle}
\def\spa#1.#2{\left\langle#1\,#2\right\rangle}
\def\spb#1.#2{\left[#1\,#2\right]}

\titleformat{\section}{\normalfont\bfseries}{\thesection.}{4pt}{}
\titlespacing{\section}{0pt}{20pt}{6pt}

\titleformat{\subsection}{\normalfont\itshape}{\thesubsection.}{4pt}{}
\titlespacing{\subsection}{0pt}{15pt}{6pt}

\titleformat{\subsubsection}{\normalfont}{\thesubsubsection.}{4pt}{}
\titlespacing{\subsubsection}{0pt}{15pt}{6pt}

\usepackage[capitalize]{cleveref}
\crefname{equation}{Eq.}{Eqs.}
\Crefname{equation}{Eq.}{Eqs.}
\newcommand{\fa}{f}
\newcommand{\Fphi}{\hat{\fa}}
\newcommand{\fineStructure}{\alpha}
\newcommand{\ax}{a}
\newcommand{\spacetime}{M_4}
\newcommand{\shiftSupport}{X_3}
\newcommand{\fluxCycle}{C_2}
\newcommand{\outBra}[1][]{\langle\Psi#1\vert}
\newcommand{\Jshift}[1][]{J_{\mathrm{s}\IfBlankTF{#1}{}{,#1}}}
\newcommand{\Jelectric}[1][]{J_{\mathrm{e}\IfBlankTF{#1}{}{,#1}}}
\newcommand{\qm}{q_{\rm m}}
\newcommand{\qe}{q_{\rm e}}

\author{Jonah Berean-Dutcher, Nathan Castet, and Julio Parra-Martinez}

\begin{document}

\begin{titlepage}
    \begin{center}
        ~\\[2cm]
        {\fontsize{25pt}{0pt} \mytitlefont
        Non-Invertible Symmetry in the Soft Limit
        }
        ~\\[0.5cm]
        Jonah Berean-Dutcher\textsuperscript{1,2},
        Nathan Castet\textsuperscript{2}, and
        Julio Parra-Martinez\textsuperscript{2}
        ~\\[0.5cm]
        \textsuperscript{1}\textit{University of British Columbia, Vancouver, BC V6T 1Z1, Canada}\\
        \textsuperscript{2}\textit{Institut des Hautes \'Etudes Scientifiques, 91440 Bures-sur-Yvette, France}
        ~\\[1.0cm]
    \end{center}
    \begin{abstract}
        \vspace{-0.7\baselineskip}
        We derive soft theorems for axions and photons in four-dimensional axion--Maxwell theory from the anomalous Ward identities of the axion-shift and electric one-form currents, which are associated with non-invertible symmetry operators.
        In the presence of a heavy dynamical monopole that also carries electric charge (a dyon), the resulting soft axion theorem contains a covariant derivative of the hard amplitude with respect to the electromagnetic $\theta$ angle, or, equivalently, the vacuum expectation value of the axion.
        Through the $\theta$ dependence of the dyon's electric charge, soft axion emission probes the Witten effect, the same response induced by moving the non-invertible axion-shift symmetry operator across an 't~Hooft line.
        We also derive a soft photon theorem, which describes the conversion of a hard photon into an axion, and vice versa, with the soft photon playing the role of the external electromagnetic field in the Primakoff effect.
    \end{abstract}
    \vfill
\end{titlepage}

\setcounter{tocdepth}{2}
\tableofcontents

\section{Introduction}\label{sec:introduction}

Goldstone's theorem relates the existence of massless particles to spontaneously broken continuous global symmetries~\cite{Goldstone:1961eq,Goldstone:1962es}. 
When the corresponding current is anomalous, however, the usual argument for masslessness no longer applies. Yet sometimes the would-be Nambu--Goldstone boson can remain massless. An example of this is the neutral pion $\pi^0$ in the chiral limit of QCD coupled to electromagnetism, which remains massless despite the ABJ anomaly~\cite{Adler:1969gk,Bell:1969ts}. Its masslessness has recently been understood as a consequence of a non-invertible chiral symmetry~\cite{Choi:2022jqy}.\footnote{See \cite{GarciaEtxebarria:2022jky} for some discussion of related aspects of spontaneous symmetry breaking for non-invertible symmetries.} Symmetries of this kind admit topological operators with no inverse under fusion~\cite{Schafer-Nameki:2023jdn,Shao:2023gho}, and have been found in systems ranging from lattice spin models~\cite{Aasen:2016dop} to four-dimensional gauge theories~\cite{Chang:2018iay,Choi:2021kmx,Kaidi:2021xfk}, and even the Standard Model~\cite{Cordova:2022ieu,Choi:2022jqy}.

Spontaneously broken symmetries also constrain the interactions of Goldstone bosons. These constraints often take the form of soft theorems. In the chiral limit of pure QCD, for example, a pion scattering amplitude vanishes when the momentum of any one pion is taken to zero \begin{equation}
    \lim_{p\to 0} \mathcal A(\pi(p)) = 0\,,
    \label{eq:adler}
\end{equation}
a result known as the Adler zero~\cite{Adler:1965ga,Low:2017mlh}.
More generally, single and multi-soft limits of scattering amplitudes encode the algebra of symmetry currents~\cite{Weinberg:1966gjf,Arkani-Hamed:2008owk,Low:2017mlh,Berean-Dutcher:2025ohp}. Does a non-invertible symmetry that protects a particle's masslessness also constrain its soft emission? 
In this paper we explore this question in the context of axion electrodynamics~\cite{Wilczek:1987mv}, the simplest model with massless particles protected by non-invertible symmetry~\cite{Yokokura:2022alv,Choi:2022fgx}.\footnote{Other consequences of non-invertible symmetries for scattering include the conservation of total electron and positron helicity in four-dimensional massless QED~\cite{Choi:2022jqy} and modified crossing relations in massive theories in $1+1$ dimensions~\cite{Copetti:2024rqj,Copetti:2024dcz}.} Studying the soft limit of scattering amplitudes in this theory gives us a way to ask in what sense the axion is a Goldstone boson of the non-invertible shift symmetry.

In axion electrodynamics, the compact axion $\ax$ has period $2\pi$ and couples to the electromagnetic field through the interaction
\begin{equation}
    S_{\rm int}=\frac{K}{8\pi^2}\int \ax\,F\wedge F\,,
\end{equation}
where $K\in \mathbb Z$ is the integer axion--photon coupling level.
This interaction gives rise to the anomalous Ward identity for the axion-shift current,
\begin{equation}
    d\star\Jshift=\frac{K}{8\pi^2}F\wedge F\,.
    \label{eq:axion-anom-current-shift}
\end{equation}
Here $\Jshift=\fa^2d\ax+\cdots$ is the axion-shift current, with $\fa$ the axion decay constant.
Let $\shiftSupport \subset \spacetime$ denote any closed three-submanifold.
Because of the anomaly, the naive symmetry operator $\exp \big( i c\int_{\shiftSupport} \star \Jshift \big)$ fails to be topological.
However, for rational numbers $p/N \in \mathbb{Q}/\mathbb{Z}$, it remains possible to construct a symmetry operator $\mathcal D_{p/N}(\shiftSupport)$ that is topological, by dressing it with a topological QFT~\cite{Choi:2022fgx,Yokokura:2022alv}.
On local operators it simply implements the axion shift symmetry $\ax(x)\mapsto \ax(x) +  2\pi  p/N$.
Any continuous axion potential invariant under this dense set of shifts must be constant, so the axion remains massless despite the anomaly.

In trivial backgrounds, $F\wedge F=d(A\wedge F)$ is a total derivative, and the bulk dynamics is insensitive to a constant axion background.
To make things interesting, we consider scattering of axions and photons with a heavy magnetic monopole.
A constant axion background acts as a $\theta$ angle and hence shifts the electric charge of the dyon, through the Witten effect~\cite{Witten:1979ey,Wilczek:1987mv}.
We find that soft axion emission probes the $\theta$ dependence of the hard scattering amplitude.
For a dyon $D$ in a nonrotating internal state, the theorem takes the schematic form
\begin{equation}
        \mathcal A(\ax(p)\mid D)
    \;\underset{p\to0}{\sim}\;
    \nabla_\theta\,\mathcal A(D).
\end{equation}
The connection in $\nabla_\theta$ describes the Berry transport of the photon states as $\theta$ varies~\cite{Berry:1984jv}.
In particular, the soft amplitude can violate the Adler zero.\footnote{Indeed, violations of the Adler zero for anomalous symmetries were explored in a different context in~\cite{Huang:2015sla}.}
This structure is reminiscent of the geometric soft theorems in~\cite{Cheung:2021yog,Derda:2024jvo} and of Witten's soft $\eta'$ theorem in large-$N$ QCD~\cite{Witten:1979vv}.

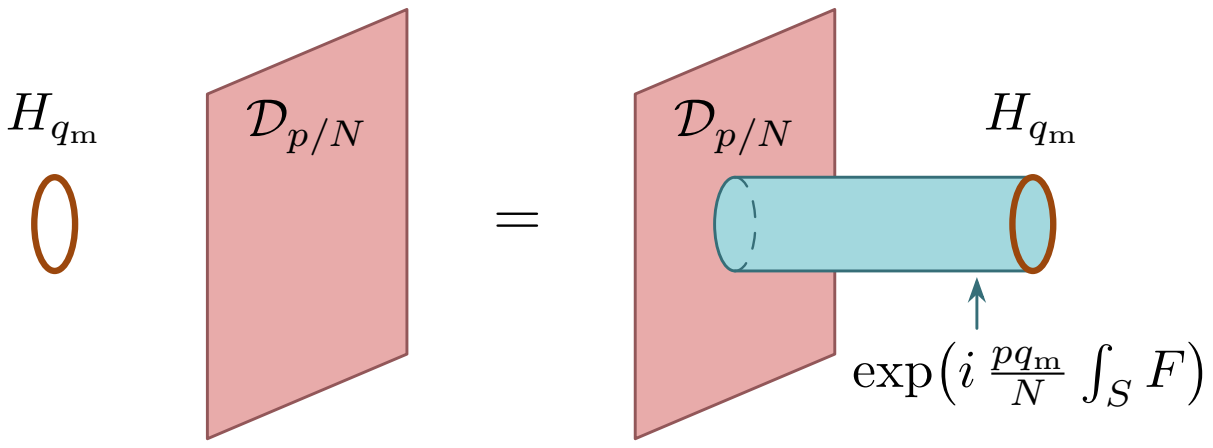
\begin{figure}[t!]
\centering
\begin{tikzpicture}[x=1cm,y=1cm,font=\footnotesize,line join=round,line cap=round]
  \definecolor{wall}{HTML}{E8ABAA}
  \definecolor{wallrim}{HTML}{925759}
  \definecolor{surface}{HTML}{A3D8DE}
  \definecolor{seam}{HTML}{366E78}
  \definecolor{loopink}{HTML}{9B470D}
  \newcommand{\drawwall}[1]{%
    \begin{scope}[shift={(#1,0)}]
      \filldraw[fill=wall,draw=wallrim,line width=.55pt]
        (-.66,-1.42)--(.66,-.86)--(.66,1.42)--(-.66,.86)--cycle;
      \node at (0,.64) {$\mathcal D_{p/N}$};
    \end{scope}}
  \drawwall{1.67}
  \draw[loopink,line width=1.2pt] (0,0) ellipse [x radius=.135,y radius=.31];
  \node[above] at (0,.38) {$H_{\qm}$};
  \node[font=\normalsize] at (3.06,0) {$=$};
  \drawwall{4.50}
  \fill[surface] (4.50,.31)--(6.47,.31)
    arc[start angle=90,end angle=-90,x radius=.135,y radius=.31]
    --(4.50,-.31)
    arc[start angle=-90,end angle=-270,x radius=.135,y radius=.31]--cycle;
  \draw[seam,line width=.55pt] (4.50,.31)--(6.47,.31) (4.50,-.31)--(6.47,-.31);
  \draw[seam,line width=.55pt] (4.50,-.31) arc[start angle=-90,end angle=-270,x radius=.135,y radius=.31];
  \draw[seam,dashed,line width=.45pt] (4.50,.31) arc[start angle=90,end angle=-90,x radius=.135,y radius=.31];
  \draw[loopink,line width=1.2pt] (6.47,0) ellipse [x radius=.135,y radius=.31];
  \node[above] at (6.47,.38) {$H_{\qm}$};
  \node at (6.46,-.99) {$\exp\!\left(i\,\frac{p \qm}{N}\int_S F\right)$};
  \draw[-{Stealth[length=1.7mm,width=1.2mm]},seam,line width=.55pt] (6.10,-.69)--(6.10,-.35);
\end{tikzpicture}
\captionsetup{font+={stretch=1.35}}
\caption{Action of the axion-shift wall $\mathcal D_{p/N}$ on a monopole line $H_{\qm}$ at $K=1$. The magnetic symmetry surface $S$, shown in blue, has one boundary on the wall and the other on the monopole worldline. Adapted from Fig.~1(a) of~\cite{Choi:2022jqy}.}
\label{fig:axion-shift-wall}
\end{figure}

The $\theta$-dependence of the dyon's charge, probed by the soft theorem, also appears in the action of the non-invertible axion-shift symmetry on a monopole.
A monopole of magnetic charge $\qm$ following a prescribed worldline $\gamma$ defines an 't Hooft line $H_{\qm}(\gamma)$.
Moving $\mathcal D_{p/N}$ across this line attaches a magnetic symmetry surface, as shown in Fig.~\ref{fig:axion-shift-wall}.
The surface supplies the electric dressing $\qm\Delta\ax/(2\pi)$ associated with the shift~\cite{Choi:2022jqy}. Hence we can interpret the soft axion theorem as a realization of the Witten effect in scattering amplitudes, and as a consequence of the non-invertible axion-shift symmetry.

The axion--photon coupling also makes the electric one-form current anomalous.
In pure axion electrodynamics the corresponding anomalous Ward identity reads
\begin{equation}
    d\star \Jelectric=\frac{K}{4\pi^2}d\ax\wedge F\,.
    \label{eq:axion-anom-current-electric}
\end{equation}
The current of the electric one-form symmetry is the two-form $\Jelectric=F/e^2+\cdots$, where $e$ is the electromagnetic coupling.
The corresponding one-form symmetry also admits non-invertible operators~\cite{Choi:2022fgx,Yokokura:2022alv}.\footnote{In addition, for $|K|>1$, the invertible axion-shift and electric one-form symmetries participate in a 3-group global symmetry~\cite{Hidaka:2020iaz,Brennan:2020ehu}.}
From its Ward identity we derive a soft photon theorem in which, in the lower-point amplitude, a hard photon is replaced by an axion, or vice versa.
These terms describe an on-shell version of the Primakoff conversion and its inverse~\cite{Primakoff:1951iae}, with the soft photon supplying the external electromagnetic field. This axion--photon conversion is additionally of phenomenological interest as it underlies experimental searches for axions (see e.g., ~\cite{Sikivie:1983ip,ADMX:2018gho}).

This paper is organized as follows: In Section~\ref{sec:setup} we introduce axion--Maxwell theory coupled to a dyon and derive its effective worldline action.
In Section~\ref{sec:soft-axion} we derive the soft axion theorem, first in the pure theory and then in the presence of the dyon.
In Section~\ref{sec:soft-photon} we present the soft photon theorem.
In Section~\ref{sec:examples} we explicitly check the soft theorems with the computation of various scattering amplitudes.
Appendices~\ref{app:feynman-rules} and~\ref{app:more-amplitudes} collect the worldline Feynman rules and additional amplitudes, respectively.

\section{Axion--Maxwell theory with a dyon}
\label{sec:setup}

\subsection{Axion--Maxwell effective theory}\label{sec:axion-maxwell}

We treat axion--Maxwell theory as a low-energy effective field theory~\cite{Georgi:1986df}, valid at energies well below a characteristic scale $\Lambda$.
The light fields are the photon and the axion, and their interactions are organized in a derivative expansion.
We work in four-dimensional Minkowski spacetime $\spacetime$ with mostly-minus signature. 
The axion is a dimensionless field of period $2\pi$, $\ax\sim\ax+2\pi$, with decay constant $\fa$. Its period in canonical normalization would be $\Fphi\equiv2\pi\fa$.
We use geometric normalization for the electromagnetic field, so that $\int_{\fluxCycle} F/(2\pi)\in\mathbb Z$ for every closed oriented two-surface $\fluxCycle\subset\spacetime$.
We write $\fineStructure=e^2/(4\pi)$ for the fine-structure constant.
The action for axion--Maxwell theory is
\begin{equation}
S_{\rm AM}[a,F] = -\frac{1}{2e^2}\int_{\spacetime} F\wedge\star F
+\frac{\fa^2}{2}\int_{\spacetime} d\ax\wedge\star d\ax
+\frac{K}{8\pi^2}\int_{\spacetime}\ax\,F\wedge F + \dots.
\end{equation}
The dots denote higher-derivative operators, such as $(F\wedge\star F)^2$ or $(d\ax\wedge\star d\ax)^2$, which are suppressed by powers of $E/\Lambda$. 
The coefficient $K$ of the axion--photon coupling is quantized.
It therefore cannot be renormalized, and the Ward identities \cref{eq:axion-anom-current-shift,eq:axion-anom-current-electric} hold exactly in the effective theory. 
Consequently, the soft theorems derived from them are insensitive to the details of the UV.
The free theory corresponds to $K=0$. 
In that case the axion and the gauge field have zero-form and one-form shift symmetries respectively
\begin{alignat}{2}
    \ax &\mapsto \ax+\lambda\,,    &\qquad &d\lambda=0\,,\\
    A    &\mapsto A+\Lambda^{(1)}\,, &       &d\Lambda^{(1)}=0\,,
\end{alignat}
with currents $\Jshift$ and $\Jelectric$~\cite{Gaiotto:2014kfa}.
For $K \in \mathbb Z$, the equations of motion are the anomalous Ward identities of \cref{eq:axion-anom-current-shift,eq:axion-anom-current-electric}.
When $K \neq 0$, both currents fail to be conserved and the corresponding shift symmetries are broken.
In the rest of this text we will use $K=1$ as this case makes expressions simpler, while possessing all the interesting properties we care about.
Since $K$ enters the interactions only through the combination $K\ax$, perturbative results for general $K$ follow from $f\to f/K$.
We restore $K$ only in the statement of the soft theorems.

\subsection{Static dyon and worldline rotor}\label{sec:worldline-rotor}

We consider scattering off a heavy dyon of physical mass $M$ and core size $R_{\rm UV}$.
Let $\omega$ denote the characteristic scale of the hard particle energies and momentum transfers in the dyon rest frame.
We work in the regime
\begin{equation}
    \omega\ll \Lambda,\;M,\;R_{\rm UV}^{-1},
\end{equation}
and below the threshold for transitions to a different internal state of the dyon.
The bulk derivative expansion is controlled by $\omega/\Lambda$.
Since the scattering does not resolve the core, we describe the dyon by a worldline $\gamma$.
Its finite size enters through higher-dimension worldline operators, such as the polarizability coupling, whose effects are suppressed by powers of $\omega R_{\rm UV}$~\cite{Goldberger:2004jt,Mogull:2020sak}.

At these energies monopole pair production is kinematically forbidden.
Closed monopole loops are then absent from the low-energy path integral, and we can use the effective worldline description. 
The light bulk fields carry no magnetic charge, so the dyon worldline cannot end on a bulk operator.
In the absence of the probe, $dF=0$ and the low-energy theory has a magnetic $U(1)$ one-form symmetry.\footnote{This is important, as fusing the axion-shift defect with its orientation reverse gives a condensation defect built from magnetic one-form symmetry surfaces. Hence breaking the magnetic symmetry would necessarily mean that the non-invertible shift symmetry is also broken~\cite{Choi:2022fgx}.} This is analogous to what happens in heavy-particle effective theories~\cite{Manohar:2000dt,Damgaard:2019lfh}, which have been argued to have emergent one-form symmetries capturing the familiar soft-photon theorem~\cite{Tizzano:2026rgr,Berean-Dutcher:2025ohp}.

For each trajectory $\gamma$, the dyon worldline is a charged insertion in the Ward identity for this symmetry,
\begin{equation}
    d\star J_{\mathrm{magnetic}}^{(2)}=\qm\,\delta^{(3)}(\gamma),
    \qquad
    J_{\mathrm{magnetic}}^{(2)}=-\frac{1}{2\pi}\star F .
\end{equation}
Here $\delta^{(3)}(\gamma)$ is the Poincar\'e dual of the worldline.\footnote{For an oriented $p$-dimensional submanifold $N\subset\spacetime$, its Poincar\'e dual $\delta^{(4-p)}(N)$ is the $(4-p)$-form, with delta-function support on $N$, defined by
$\int_N\omega=\int_{\spacetime}\omega\wedge\delta^{(4-p)}(N)$ for every $p$-form $\omega$.} 
Thus $\int_{S^2} F/(2\pi)=\qm$ on a positively oriented sphere linking $\gamma$ once. This flux is invariant under deformations of the sphere that avoid the worldline.
Note that the non-invertible operator $\mathcal D_{p/N}(\shiftSupport)$ remains topological away from $\gamma$.
Moving it across $\gamma$ attaches the magnetic surface shown in Fig.~\ref{fig:axion-shift-wall}.

Choose a Dirac sheet $\Sigma$ with $\partial\Sigma=\gamma$, and denote its Poincar\'e dual by $\delta^{(2)}(\Sigma)$. 
For a dyon line with electric and magnetic charge labels $(\qe,\qm)$, the action is
\begin{equation}
    S_{\rm AM + dyon} = S_{\rm AM}[a,dA]
    + \int_\Sigma \Big[\Big(\qe +\frac{\qm\ax}{2 \pi} \Big) d A - g\star d A\Big] + \dots,
    \qquad g = \frac{2\pi \qm}{e^2}=\frac{\qm}{2\fineStructure}.
    \label{eq:axion-maxwell-static-dyon}
\end{equation}
The new $\Sigma$ term is a Wilson--'t Hooft line, with an extra $\ax d A$ coupling, which is necessary for consistency\footnote{A convenient way to introduce a magnetic monopole, while still using a globally defined gauge field $A$, goes back to Dirac~\cite{Dirac:1948um} (see e.g.~\cite{Shnir:2005vvi} for a review). The physical field strength is defined as $F = dA + 2\pi \qm\,\delta^{(2)}(\Sigma)$, which satisfies $dF = 2\pi \qm\,\delta^{(3)}(\gamma)$. Intuitively, $dA$ has a Dirac sheet $-2\pi \qm\,\delta^{(2)}(\Sigma)$, which is removed from the physical field. Then up to field-independent contact terms $S_{\rm AM + dyon} = S_{\rm AM}[a,F]$. Removing the $\ax\, dA$ term makes the Dirac sheet physical.}.
It corresponds to the explicit implementation of the Witten effect. Under a shift $\ax\mapsto\ax+\lambda$, the action transforms as
\begin{align}
    \delta_{\lambda} S_{\rm AM + dyon} = \qm \frac{\lambda}{2\pi} \int_\gamma A.
    \label{eq:axion-anomaly}
\end{align}
Because $\delta_{2 \pi} S_{\rm AM + dyon} \neq 0$, the $\ax \sim \ax + 2\pi$ gauge symmetry is broken, and the axion is not periodic anymore.
A counterterm $-\frac{\qm}{2\pi}\int_\gamma\ax A$ would restore periodicity but break gauge invariance; there is a mixed gauge anomaly between axion periodicity and electromagnetic gauge invariance on the monopole worldline~\cite{Fukuda:2020imw}.
One option for restoring the periodicity of the axion field is the introduction of a new, compact degree of freedom $\sigma \sim \sigma + 2 \pi \vert \qm\vert$ on the worldline~\cite{Choi:2022fgx,Callan:1984sa}.\footnote{Such a degree of freedom is indeed present in the standard UV completion of monopoles. For an 't~Hooft--Polyakov monopole~\cite{tHooft:1974kcl,Polyakov:1974ek}, where the photon is the unbroken $U(1)$ of a non-Abelian gauge group broken by an adjoint scalar, global $U(1)$ rotations of the monopole configuration give rise to a compact collective coordinate~\cite{Julia:1975ff,Tomboulis:1975qt,Brennan:2023tae}.}
Under a gauge transformation $A \to A + d \epsilon$ this rotor transforms as $\sigma \to \sigma + \qm \epsilon$, and a minimal action for the rotor~\cite{Fan:2021ntg} is
\begin{equation}
    S_{\rm rot.}=\int d\tau\left[
        \frac{\ell}{2h}(D_\tau\sigma)^2
        +\frac{\ax(x(\tau))}{2\pi}D_\tau\sigma
        + \dots
    \right], \qquad 
    D_\tau\sigma=\dot\sigma-\qm A_\tau,
    \label{eq:rotor-action}
\end{equation}
where $A_\tau=\dot x^\mu A_\mu(x(\tau))$ and $h(\tau)$ is the einbein, which defines the metric $ds^2 = h^2(\tau) d\tau^2$ on the worldline.
The dimensionful Wilson coefficient $\ell$ describes the ``stiffness'' of the rotor.
Under the shift $\ax \mapsto \ax + 2 \pi$, this action transforms as
\begin{equation}
    \delta_{2 \pi} S_{\rm rot.} = - \qm \int_\gamma A,
\end{equation}
which exactly compensates the anomaly in Eq.~\eqref{eq:axion-anomaly}.
Any higher-order operator in \cref{eq:rotor-action} that is gauge-invariant and does not modify this equality is a priori allowed in the EFT.

Finally, since the axion is massless and has no potential, its value $ \ax_\infty = \theta $ at spatial infinity is not fixed by the dynamics, and each value labels a distinct vacuum. 
We perform a field redefinition $\ax\to\theta + \ax$, so that from now on $\ax$ vanishes at infinity and $\theta$ labels the vacuum.
The bulk axion coupling term becomes $\frac{1}{8\pi^2}\int(\theta+\ax)\,F\wedge F$, and the rotor coupling likewise becomes $\frac{\theta+\ax}{2\pi}D_\tau\sigma$. Thus the vacuum expectation value of the axion effectively yields an electromagnetic $\theta$ term.

\subsection{Dynamical dyon and effective action}\label{sec:dyon-effective-action}

Many of the interesting effects that appear from the interaction of axion--Maxwell theory and a dyon disappear when the dyon's trajectory is held fixed.
In order to observe these effects, we keep the dyon's mass $m$ finite and make the worldline dynamical. Thus the full action for axion--Maxwell, with a dynamical dyon, is
\begin{equation}
    S = S_{\rm AM}[\theta+a, dA]
    + \int_\Sigma \Big[\Big(\qe + \frac{\qm ( \theta + \ax)}{2 \pi} \Big) d A - g\star d A\Big] + S_{\rm wl.} + S_{\rm rot.},
    \qquad g = \frac{\qm}{2\fineStructure}.
\label{eq:full-action}
\end{equation}
Here the Witten effect appears clearly, as a $\frac{\qm \theta}{2 \pi}$ shift in the electric charge of the dyon.
The new worldline term $S_{\rm wl.}$ makes the dyon dynamical, by allowing interactions between the fields and the trajectory $\gamma$.
In Polyakov form it reads
\begin{equation}
S_{\rm wl.} = - \frac{m}{2} \int \! d\tau \left[h^{-1} \dot x^2(\tau) + h(\tau) \right] + \dots,
\end{equation}
with $h(\tau)$ the einbein.

To compute amplitudes we want a description in terms of the dyon’s asymptotic data, with the rotor in a definite state.
The rotor action depends on $\sigma$ only through $\dot\sigma$, so $\sigma$ is cyclic and its conjugate momentum
\begin{equation}
    p_\sigma = \frac{\partial L_{\rm rot.}}{\partial \dot\sigma} = \frac{\ell}{h}D_\tau\sigma + \frac{\theta+\ax}{2\pi},
\end{equation}
is conserved.
To eliminate $\sigma$, we consider the phase-space path integral
\begin{equation}
    \int \mathcal D \sigma \mathcal D p_\sigma \exp \left(i \int d\tau (p_\sigma \dot \sigma - H_{\rm rot.}) \right), \qquad H_{\rm rot.} =  \frac{h}{2\ell}\Big(p_\sigma-\frac{\theta+\ax}{2\pi}\Big)^2 + \qm p_\sigma A_\tau.
\end{equation}
As $\sigma$ appears only in $p_\sigma\dot\sigma$, the integral over $\sigma$ imposes $\dot p_\sigma = 0$, and the momentum takes a constant value $p_\sigma\in\mathbb Z/|\qm|$, which labels the asymptotic state of the dyon.\footnote{Quantization of the momentum follows from the compactness of $\sigma$. Summing over paths with winding number $w$, the term $\int \frac{d}{d\tau}( p_\sigma \sigma) = 2\pi|\qm|w\,p_\sigma$ produces $\sum_w e^{2\pi i|\qm|wp_\sigma}$, which by Poisson resummation restricts $p_\sigma\in\mathbb Z/|\qm|$. This is analogous to Kaluza--Klein momentum on a compact extra dimension: $p_\sigma$ contributes to the mass and to the electric charge of the dyon, and $\theta$ plays the role of a Wilson line around the circle, shifting the allowed momenta.} 
The rotor action is thus replaced by
\begin{equation}
    S_{\rm rot.}\;\to\;-\int d\tau\,\Big[\frac{h}{2\ell}\Big(p_\sigma - \frac{\theta+\ax}{2\pi}\Big)^2 + \qm\,p_\sigma A_\tau\Big].
    \label{eq:rotor-effective-action}
\end{equation}
The second term is an electric charge $-\qm p_\sigma$ carried by the rotor.
Together with the sheet coupling in Eq.~\eqref{eq:full-action}, the total electric charge of the dyon is $Q = \qe + \qm\big(\frac\theta{2\pi}-p_\sigma\big)$.
The first term is (minus) the rotor energy, which adds to the dyon's rest mass. 
Together with $S_{\rm wl.}$ it gives
\begin{equation}
    -\frac{m}{2}\int d\tau\,\Big(\frac{\dot x^2}{h} + \frac{h}{m^2}M(\ax)^2\Big),
    \qquad
    M(\ax)^2 = m^2 + \frac{m}{\ell}\Big(p_\sigma - \frac{\theta+\ax}{2\pi}\Big)^2 .
    \label{eq:effective-wl}
\end{equation}
Here we integrated the rotor, ignoring higher-order couplings in the effective theory.
If we include them, the effective worldline action keeps the form \cref{eq:effective-wl}, with a generic mass  $M(a)$. At fixed $p_\sigma$ it depends on the axion only through $\theta+\ax$, and we expand it as
\begin{equation}
    M(\ax)^2=\sum_{n\ge0}\frac{c_n}{n!}\,\ax^n,
    \qquad
    c_n(\theta)=\partial_\ax^nM(\ax)^2\big\vert_{\ax=0},
    \qquad
    \frac{dc_n}{d\theta}=c_{n+1}.
\end{equation}
With $M\equiv M(0)$, we write the linear and quadratic couplings as
\begin{equation}
    \Omega(\theta)=-\frac{\pi}{M}c_1(\theta),\qquad
    \chi(\theta)=\frac{\pi}{M}c_2(\theta).
    \label{eq:rotor-axion-couplings}
\end{equation}
The axion charge $\Omega$ sources the long-range field $\ax(\mathbf x)\sim\Omega/(f^2 r)$ and gives the dyon axion hair~\cite{Fischler:1983sc}, while $\chi$ sets the strength of the two-axion interaction on the worldline.
If the rotor action~\eqref{eq:rotor-action} has no $\ax$ dependence beyond the linear term, then $\Omega$ is the angular velocity of the rotor at asymptotic time, and $\chi=1/(2\pi I)$ is related to its moment of inertia.

The Nambu--Goto form for the effective worldline action~\eqref{eq:effective-wl} (i.e.\ with the einbein integrated out) is
\begin{equation}
    - \int \! d \tau \, M(\ax) \sqrt{\dot x^2}.
\end{equation}
The rotor gives the dyon an axion-dependent effective mass.\footnote{
A similar notion arises in scalar--tensor theories of gravity.
There a compact body is described as a point particle with a field-dependent mass $m_A(\varphi)$.
In that context, $\Omega$ and $\chi$ are the analogues of the scalar charges, or sensitivities set by $\partial_\varphi\ln m_A$ and $\partial^2_\varphi\ln m_A$~\cite{Damour:1992we,Kuntz:2019zef}.}
For perturbation theory we gauge-fix the einbein.
Its equation of motion is $\dot x^2 = \frac{h^2}{m^2}M(\ax)^2$.
Asymptotically, $\ax=0$ and the dyon follows the straight line $\bar x(\tau)=b+u\tau$, where $u$ is its four-velocity and $b$ is the point on the line at $\tau=0$.
Choosing $h_0 = m/M$ sets $u^2 = 1$, so that $\tau$ is asymptotically the proper time of the dyon.

The effective action for axion--Maxwell theory, coupled to a dynamical dyon is therefore
\begin{multline}
    S_{\rm eff.} = S_{\rm AM}[\theta + a, dA]
    + \int_\Sigma \Big[\Big(Q + \frac{\qm\ax}{2 \pi} \Big) d A - g\star d A\Big]\\
    -\int \!d\tau\,\left[\frac{M}{2}\left(\dot x^2 + \frac{M(\ax)^2}{M^2}\right) + \dots\right].
    \label{eq:effective-action}
\end{multline}
The dots in \cref{eq:effective-action} denote finite-size worldline operators.
At the order we consider, the effective action describes a dyon in a fixed rotor state $p_\sigma$ through its electric and magnetic charges $Q$ and $g$ and its mass function $M^2(\ax)$.
Apart from the bulk topological term, the $\theta$ dependence enters through the electric charge and the mass function.
In what follows we will show how soft axion emission probes the dependence of a scattering amplitude on these parameters.

\section{The soft axion theorem}\label{sec:soft-axion}

The soft axion theorem follows from the anomalous Ward identity for the axion-shift current.
For a photon with polarization $\varepsilon_i$, the linearized field strengths are $F_i^{\mu\nu}=k_i^\mu\varepsilon_i^\nu-k_i^\nu\varepsilon_i^\mu$, and $\tilde F_{\mu\nu}=\tfrac12\epsilon_{\mu\nu\rho\sigma}F^{\rho\sigma}$, with $\epsilon_{0123}=-\epsilon^{0123}=+1$. 

\subsection{Pure axion--Maxwell theory}\label{sec:soft-axion-pure}
Let $\Psi$ denote a hard external state of photons and/or axions, with all momenta taken outgoing.
We write $\mathcal A(\Psi)$ for the corresponding scattering amplitude.
Let $\mathcal A(\Psi,\ax(p))$ be that same amplitude, with an additional axion of momentum~$p$.
Restoring the level $K$, the soft theorem as $p\to 0$ reads
\begin{equation}
    \mathcal A(\Psi,\ax(p)) = \frac{K}{\fa}\frac{i \fineStructure}{2\pi}\,h_{\rm tot}\,\mathcal A(\Psi) + \mathcal O(p),
    \qquad h_{\rm tot} \equiv \sum_{\gamma_j \in \Psi}h_j,
    \label{eq:soft-axion-pure}
\end{equation}
where $h_j=\pm1$ is the helicity of the $j$th hard photon.
For an ordinary Goldstone boson, the soft limit would vanish (the Adler zero~\cite{Adler:1965ga}).
Here the soft factor is understood as a Berry connection as we will explain in \cref{sec:berry-connection}.

\paragraph{Derivation.}
At $K=1$, the anomalous conservation equation
\begin{equation}
    d\star \Jshift = \frac{1}{8\pi^2}\,dA\wedge dA
    \label{eq:ward-pure}
\end{equation}
holds as a Schwinger--Dyson equation inside correlation functions, up to contact terms.
These contact terms are removed by LSZ reduction, so they do not contribute to scattering amplitudes.
The shift current has components $\Jshift^\mu=\fa^2\partial^\mu\ax+\Jshift[H]^\mu$. The higher-derivative operators contributing to $\Jshift[H]^\mu$ depend on the axion only through $d\ax$ and therefore leave the right-hand side unchanged.
Taking the matrix element between the vacuum and the outgoing on-shell state $\outBra$, with $\mathcal O(p)=\int d^4x\,e^{ip\cdot x}\mathcal O(x)$, we find
\begin{equation}
    -\fa^2p^2\,\outBra\ax(p)\rangle - i\,p_\mu\outBra \Jshift[H]^\mu(p)\rangle = \frac{i}{8\pi^2}\,p_\mu\outBra(\tilde F^{\mu\nu}A_\nu)(p)\rangle ,
    \label{eq:axion-ward-momentum}
\end{equation}
where we use the shorthand $\outBra\mathcal O(p)\rangle\equiv\outBra\mathcal O(p)\vert0\rangle$.

After LSZ reduction, the first term gives the amplitude with one additional soft axion,
\begin{equation}
    -\fa\,p^2\outBra\ax(p)\rangle\xrightarrow{\;p\to0\;}\mathcal A(\Psi,\ax(p)) ,
\end{equation}
where the factor $p^2$ discards any part of the matrix element without a pole at $p^2=0$.

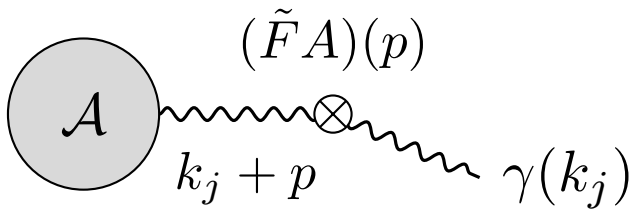
\begin{figure}[t]
    \centering
    \begin{tikzpicture}[baseline={(0,-3pt)},font=\small,
    photon/.style={draw,decorate,decoration={snake,amplitude=1.2pt,segment length=5pt}},
    wlx/.style={font=\footnotesize},
    insertion/.style={circle,draw,fill=white,minimum size=7pt,inner sep=0pt,
      path picture={\draw (path picture bounding box.south west)--(path picture bounding box.north east)
                          (path picture bounding box.north west)--(path picture bounding box.south east);}}]
  \filldraw[fill=gray!30] (0,0) circle [radius=.5];
  \node at (0,0) {$\mathcal A$};
  \coordinate (v) at (1.65,0);
  \draw[photon, line width=.6pt] (.5,0) -- (v);
  \node[wlx,below=3pt] at (1.07,0) {$k_j+p$};
  \draw[photon, line width=.6pt] (v) -- (2.62,-.42) node[right] {$\gamma(k_j)$};
  \node[insertion] at (v) {};
  \node[wlx,above=4pt] at (v) {$(\tilde F A)(p)$};
\end{tikzpicture}
    \caption{Insertion of the Chern--Simons current $\tilde F^{\mu\nu}A_\nu$ on an external photon leg.}
    \label{fig:soft-axion-cs}
\end{figure}

Up to terms proportional to the equations of motion, all operators in $\Jshift[H]^\mu$ are at least cubic in the fields, e.g.\ $(\partial\ax)^2\partial^\mu\ax$ or $F_{\rho\sigma}F^{\rho\sigma}\partial^\mu\ax$.
For generic momenta, the explicit factor of $p$ in $p_\mu\outBra \Jshift[H]^\mu(p)\rangle$ could only be compensated by an external-leg pole $1/(k_j+p)^2=1/(2p\cdot k_j)$.
At tree level, no cubic operator can create such a pole, the matrix element is therefore regular, and $p_\mu\outBra \Jshift[H]^\mu(p)\rangle=\mathcal O(p)$.\footnote{Beyond tree level, loops can generate such poles. The residues factorize into matrix elements $\sum_I \langle j(k)|\Jshift[H]^\mu(0)|I(k)\rangle \mathcal A(\Psi_{j \to I})$ between one-particle states $\vert I(k)\rangle$. These vanish because the operators in $\Jshift[H]^\mu$ all have mass dimension greater than three (with fields in canonical normalization, and ignoring dimensionful constants), while all Lorentz invariants built from an on-shell massless momentum and its polarization vanish, $k^2=k\cdot\varepsilon=0$.}
On shell and as $p\to0$, \cref{eq:axion-ward-momentum} therefore gives
\begin{equation}
    \mathcal A(\Psi,\ax(p)) = \frac{i}{8\pi^2\fa}\,p_\mu\outBra(\tilde F^{\mu\nu}A_\nu)(p)\rangle + \mathcal O(p).
    \label{eq:axion-adler}
\end{equation}
If the matrix element on the right-hand side were regular as $p\to0$, the explicit factor of $p$ would make the soft limit vanish, giving the usual Adler zero.
However, the Chern--Simons current $\tilde F^{\mu\nu}A_\nu$ is bilinear in the photon field, so the previous argument does not apply: it can be inserted on an external photon leg as in~\cref{fig:soft-axion-cs}.
The matrix element is computed by inserting the operator into the diagrams of $\mathcal A(\Psi)$, with the vertex
\begin{equation}
    p_\mu(\tilde F^{\mu\nu}A_\nu)(p)\;\to\;I^{\nu\sigma}(p;k_1,k_2)=-2i\,\epsilon^{\nu\sigma\alpha\beta}k_{1\alpha}\,p_\beta = -8\pi^2\,V^{\nu\sigma}_{\ax\gamma\gamma}(p;k_1,k_2),
\end{equation}
where $(2\pi)^4\delta^{(4)}(p+k_1+k_2)$ is implicit.
This vertex is of order $p$, but when inserted on external photon leg $j$ it multiplies a propagator $-ie^2/(2p\cdot k_j)$ of order $p^{-1}$.
Writing $i\mathcal A(\Psi)=e\,\varepsilon_{j\lambda}\Gamma_j^\lambda$, the insertion gives
\begin{equation}
    e\,\varepsilon_{j\nu}\,(-2i)\,\epsilon^{\nu\sigma\alpha\beta}k_{j\alpha}p_\beta\,\frac{-ie^2}{2p\cdot k_j}\,\Gamma_{j\sigma}
    =-4\pi i\fineStructure\,\mathcal A(\Psi)\big|_{\varepsilon_j\to\varepsilon'_j},
    \qquad
    {\varepsilon'_j}^{\sigma}=\frac{\tilde F_j^{\sigma\beta}p_\beta}{p\cdot k_j}.
\end{equation}
On shell, $k_j\cdot\varepsilon'_j=0$, and one can show that $F_j\big\vert_{\varepsilon_j \to \varepsilon_j'}=-\tilde F_j$.
It corresponds to an electromagnetic duality rotation $F_j\to-\tilde F_j$ of the external photon.
For generic hard momenta, insertions on internal lines are suppressed by $p$ and do not contribute to the soft limit.
Summing over the external photons, we obtain
\begin{equation}
    \lim_{p\to0}p_\mu\outBra(\tilde F^{\mu\nu}A_\nu)(p)\rangle
    =4\pi i\fineStructure\sum_{\gamma_j \in \Psi}\mathcal A(\Psi)\big|_{F_j\to\tilde F_j}
    =4\pi\fineStructure\,h_{\rm tot}\,\mathcal A(\Psi) ,
\end{equation}
where the last form holds in the helicity basis, $\tilde F_j=-ih_jF_j$.
Inserting this into \cref{eq:axion-adler} gives the soft theorem \cref{eq:soft-axion-pure} at $K=1$.

\subsection{Scattering off a dyon}\label{sec:soft-axion-dyon}

We write $\mathcal A(\Psi\mid D)$ for scattering of the hard photons and axions in $\Psi$ with the dyon of Section~\ref{sec:setup} in the initial and final states. 
We strip a factor of $(2\pi)\delta(u\cdot P_{\rm tot})e^{ib\cdot P_{\rm tot}}$ from each dyon amplitude, where $P_{\rm tot}$ is the sum of all outgoing momenta.\footnote{This factor replaces the usual momentum-conserving $\delta$. In a worldline EFT, the full translation subgroup is broken to translation along the background trajectory.}
The delta function enforces energy conservation in the dyon rest frame. 
As $p\to0$ the soft theorem reads\footnote{Energy conservation allows one to eliminate one Lorentz-invariant product $(u \cdot k_i)$ from the amplitude. For the theorems to hold, the same $(u \cdot k_i)$ must be eliminated from both sides, and $\partial_u$ must be applied before using $u^2=1$.}
\begin{equation}
        \mathcal A(\Psi,\ax(p)\mid D)
        = \frac{K}{\fa}\left[\frac{1}{M} \frac{d M}{d \theta}
        \left(\frac{p\cdot k_{\rm tot}}{(u\cdot p)^2}
        +\frac{p\cdot\partial_u}{u\cdot p}\right)
        +\nabla_\theta\right]
        \mathcal A(\Psi\mid D)+\mathcal O(p).
    \label{eq:soft-axion-dyon}
\end{equation}
The dyon makes $\theta$ physical through the Witten effect $Q(\theta)$, and through its $\theta$-dependent mass $M^2(\theta)$.
Thus $(d/d\theta)\vert_M$ completes the helicity phase into a covariant derivative discussed in~\cref{sec:berry-connection}. 
In the helicity basis
\begin{equation}
    \nabla_\theta= \left.\frac{d}{d\theta}\right|_M +\frac{i\alpha}{2\pi}\,h_{\rm tot}, \qquad \left.\frac{d}{d\theta}\right|_M = \frac{d Q}{d \theta}\,\partial_Q+\sum_{n\ge1}\frac{d c_n}{d \theta}\,\partial_{c_n},
    \label{eq:covariant-derivative}
\end{equation}
where the partial derivatives on the right-hand side are taken with the couplings of the effective theory $\{e,f,K,Q,g,M,c_1,c_2,...\}$ treated as independent.
Note that the total derivative in~\cref{eq:covariant-derivative} is taken at fixed $M$.
Indeed, the effect of the $\theta$-dependence of the mass $M(\theta)$ is accounted for already in~\cref{eq:soft-axion-dyon}.
A natural question is why this contribution does not take the chain-rule form $(dM/d\theta)\,\partial_M$.
The reason is that a soft axion is not exactly a shift of~$\theta$: it carries a small gradient.
The longitudinal part of this gradient changes the mass along the trajectory, and indeed gives back the chain-rule term once $p$ in the recoil terms is split as $p_\perp+(u\cdot p)\,u$.
The transverse part instead deflects the dyon, shifting its impact parameter and velocity by $\delta b\propto p_\perp/(u\cdot p)^2$ and $\delta u\propto p_\perp/(u\cdot p)$.
The two contributions combine to give the recoil term in \cref{eq:soft-axion-dyon}.

The soft theorem has a structure which is similar to the geometric soft theorems of~\cite{Cheung:2021yog,Derda:2024jvo}, in which soft scalar emission acts as a covariant derivative on the moduli space of vacua ($\theta$ here), plus pole terms for hard particles with vacuum-dependent mass.

At leading order in $1/\fa$, the lower-point amplitude depends on $c_n$ only through the worldline vertex with $n$ external axions.\footnote{The coefficient $c_n$ appears only in the vertices $W^{(m)}_{\ax^n}$, with $n$ axion legs and $m$ worldline fluctuations. For fewer than $n$ external axions, diagrams containing these vertices are subleading in $1/\fa$.} The term $(dc_n/d\theta) \partial_{c_n}$ therefore contributes at leading order only if the lower-point amplitude contains at least $n$ hard axions.
More generally, for a given order in $1/\fa$ and number of hard axions, the series of derivatives always terminates.

\paragraph{Derivation.}
In the presence of the dyon, the anomalous conservation equation has extra source terms
\begin{equation}
    d\star \Jshift = \frac{1}{8\pi^2}\,dA\wedge dA + \frac{\qm}{2\pi}\,\delta^{(2)}(\Sigma)\wedge dA - \frac{\partial_\ax M^2(\ax)}{2M}\,\rho_\gamma\star 1,
    \label{eq:ward-dyon}
\end{equation}
where $\rho_\gamma(x)=\int d\tau\,\delta^{(4)}\big(x-x(\tau)\big)$.
Because the mass only depends on the axion through $\theta + \ax$, $\partial_\ax M^2(\ax) = \partial_\theta M^2(\ax)$.
In momentum space the Ward identity reads
\begin{multline}
    -\fa^2p^2\outBra\ax(p)\rangle - ip_\mu\outBra \Jshift[H]^\mu(p)\rangle
    = \frac{i}{8\pi^2}\,p_\mu\outBra(\tilde F^{\mu\nu}A_\nu)(p)\rangle
    + \frac{\qm}{2\pi}\outBra\int_\Sigma e^{ip\cdot x}\,dA\,\rangle \\
    - \frac{1}{2M}\sum_{n\ge0}\frac{1}{n!}\frac{d c_n}{d \theta}\outBra\int d\tau\,e^{ip\cdot x(\tau)}\,\ax(x(\tau))^n\rangle .
    \label{eq:ward-dyon-fourier}
\end{multline}
In the on-shell soft limit $p\to0$, the left-hand side gives $\fa\,\mathcal A(\Psi,\ax(p)\mid D)$, the higher-derivative corrections in $\Jshift[H]^\mu$ do not contribute, and the Chern--Simons term becomes $\frac{i\fineStructure}{2\pi}h_{\rm tot}\,\mathcal A(\Psi\mid D)$.
A zero-momentum insertion of $\partial_\lambda S$ gives $\partial_\lambda\mathcal A(\Psi\mid D)$ with all other parameters held fixed.

\begin{figure}[t]
\centering
\hspace*{\fill}
\subfloat[\label{fig:soft-axion-dyon-sheet}]{%
  \begin{tikzpicture}[baseline={(0,-3pt)},font=\small,
      photon/.style={draw,decorate,decoration={snake,amplitude=1.2pt,segment length=5pt}},
      worldline/.style={thick,dotted},
      wlx/.style={font=\footnotesize},
      insertion/.style={circle,draw,fill=white,minimum size=7pt,inner sep=0pt,
        path picture={\draw (path picture bounding box.south west)--(path picture bounding box.north east)
                            (path picture bounding box.north west)--(path picture bounding box.south east);}}]
    \shade[bottom color={rgb,255:red,163;green,216;blue,222},top color=white]
      (-1.4,0) rectangle (2.75,1.40);
    \draw[worldline] (-1.4,0) -- (2.75,0);
    \node[text={rgb,255:red,54;green,110;blue,120}] at (-1.05,1.0) {$\Sigma$};
    \coordinate (s) at (1.10,.90);
    \draw[photon,line width=.6pt] (40:.5) -- (s);
    \filldraw[fill=gray!30] (0,0) circle [radius=.5];
    \node at (0,0) {$\mathcal A$};
    \node[insertion] at (s) {};
    \node[wlx,right=3pt] at (s) {$F(p)$};
    \path (0,-1.68) (0,1.45); % common height, so the subfigure labels line up
  \end{tikzpicture}}
\hfill
\subfloat[\label{fig:soft-axion-dyon-recoil}]{%
  \begin{tikzpicture}[baseline={(0,-3pt)},font=\small,
      worldline/.style={thick,dotted},
      wlx/.style={font=\footnotesize},
      insertion/.style={circle,draw,fill=white,minimum size=7pt,inner sep=0pt,
        path picture={\draw (path picture bounding box.south west)--(path picture bounding box.north east)
                            (path picture bounding box.north west)--(path picture bounding box.south east);}}]
    \coordinate (v) at (1.85,0);
    \draw[worldline] (-1.4,0) -- (0,0);
    \draw[worldline] (v) -- (2.55,0);
    \draw[line width=1.2pt] (.5,0) -- (v);
    \filldraw[fill=gray!30] (0,0) circle [radius=.5];
    \node at (0,0) {$\mathcal A$};
    \node[insertion] at (v) {};
    \node[wlx,above] at (1.8,.15) {$\delta x$};
    \node[font=\scriptsize,below=1pt] at (1.3,-.1) {$1/(u\cdot p)^2$};
    \path (0,-1.68) (0,1.45); % common height, so the subfigure labels line up
  \end{tikzpicture}}
\hfill
\subfloat[\label{fig:soft-axion-dyon-contact}]{%
  \begin{tikzpicture}[baseline={(0,-3pt)},font=\small,
      worldline/.style={thick,dotted},
      wlx/.style={font=\footnotesize},
      insertion/.style={circle,draw,fill=white,minimum size=7pt,inner sep=0pt,
        path picture={\draw (path picture bounding box.south west)--(path picture bounding box.north east)
                            (path picture bounding box.north west)--(path picture bounding box.south east);}}]
    \coordinate (v) at (1.9,0);
    \draw[worldline] (-1.4,0) -- (2.55,0);
    \draw[dashed,line width=.8pt] (v) to[bend left=30] (-15:.5);
    \draw[dashed,line width=.8pt] (v) to[bend left=75] (-85:.5);
    \node[font=\scriptsize] at (.92,-.45) {$\vdots$};
    \node[wlx] at (.68,-.54) {$n$};
    \draw[dashed,line width=.8pt] (v) -- (2.3,-1.0) node[below] {$k_i$};
    \filldraw[fill=gray!30] (0,0) circle [radius=.5];
    \node at (0,0) {$\mathcal A$};
    \node[insertion] at (v) {};
    \node[wlx,above=2pt] at (v) {$\frac{dc_n}{d\theta}\,\ax^n$};
    \path (0,-1.68) (0,1.45); % common height, so the subfigure labels line up
  \end{tikzpicture}}
\hspace*{\fill}
\caption{New contributions to the soft axion theorem with a dyon. The dotted line represents the dyon's background trajectory, and $\otimes$ marks operator insertions from~\cref{eq:ward-dyon-fourier}. (a) is the Dirac sheet or Witten effect term. 
The worldline term at $n=0$ is (b), which gives the recoil in the soft theorem, and (c) for $n \geq 1$ gives the $c_n$ tower of the covariant $\theta$-derivative.}
\label{fig:soft-axion-dyon}
\end{figure}
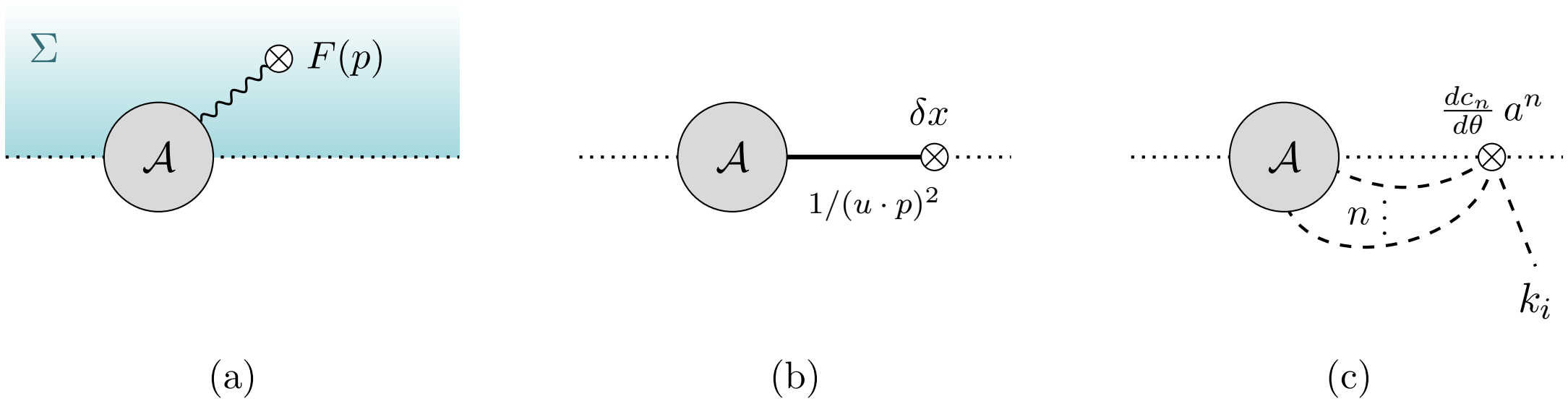

At $p=0$, the Dirac sheet term is $\frac{\qm}{2\pi} \partial_Q S$.
The corrections of order $p$ are not enhanced by any singular contribution, so the sheet term represented in~\cref{fig:soft-axion-dyon-sheet} contributes
\begin{equation}
    \frac{\qm}{2\pi}\outBra\int_\Sigma e^{ip\cdot x}\,dA\,\rangle \xrightarrow{p\to0} \frac{\qm}{2\pi}\,\partial_Q\mathcal A(\Psi\mid D).
\end{equation}
This is the Witten effect translated into amplitudes. 

Since $c_1=2M\,dM/d\theta$, the $n=0$ worldline term gives the tadpole insertion $-\frac{dM}{d\theta}\int d\tau\,e^{ip\cdot x(\tau)}$.
Expanding $x(\tau)=b+u\tau+\delta x(\tau)$, its term without worldline fluctuations $\delta x$ is supported at $u\cdot p=0$ and does not contribute. 
The term linear in $\delta x$ is of order $p$ but attaches to the rest of the diagram through the fluctuation propagator $-i\eta_{\rho\sigma}/M(u\cdot p)^2$, represented in~\cref{fig:soft-axion-dyon-recoil}.
Let $\mathcal A_{\sigma}(\Psi,\delta x\mid D)$ be the amplitude with one extra worldline fluctuation, stripped of its worldline polarization.
Its leading and subleading behavior as $p\to0$ is fixed by the soft-worldline theorem of~\cite{He:2025how, Castet:2026gao}\footnote{For a fluctuation of energy $\omega\to0$, the theorem states $\mathcal A^\sigma(\Psi,\delta x\mid D)=i\big(k_{{\rm tot}}^\sigma-\omega\,\partial_{u_\sigma}\big)\mathcal A(\Psi\mid D)+\mathcal O(\omega^2)$.}
\begin{equation}
    -\frac{dM}{d\theta}\,ip_\rho\,\frac{-i\,\eta^{\rho\sigma}}{M(u\cdot p)^2}\;i \mathcal A_{\sigma}(\Psi,\delta x\mid D)
    = \frac{1}{M}\frac{dM}{d\theta}\left(\frac{p\cdot k_{\rm tot}}{(u\cdot p)^2}+\frac{p\cdot\partial_u}{u\cdot p}\right)\mathcal A(\Psi\mid D)+\mathcal O(p).
\end{equation}
This is the soft factor of a heavy scalar whose mass $M(\ax)$ depends on the axion. 
A soft axion changes the mass of the dyon, and the change is resolved by its recoil.
Terms with additional worldline fluctuations are suppressed in the soft limit.

The terms with $n\ge1$ are contact operators of order $p^0$. At $p=0$, the operator $-\frac{c_{n+1}}{2M\,n!}\int d\tau\,\ax^n$ equals $c_{n+1}\left.\frac{\partial S}{\partial c_n}\right|_M$, since $c_n$ enters the action only through $-\frac{c_n}{2M\,n!}\int d\tau\,\ax^n$. These terms, collectively represented in~\cref{fig:soft-axion-dyon-contact}, therefore contribute
\begin{equation}
    \sum_{n\ge1}\frac{d c_n}{d \theta}\partial_{c_n} \mathcal A(\Psi\mid D).
\end{equation}
Collecting all the contributions, the anomalous Ward identity \eqref{eq:ward-dyon-fourier} produces our soft theorem \eqref{eq:soft-axion-dyon}.

\subsection{Helicity phase as a Berry connection}\label{sec:berry-connection}

The asymptotic photon states depend on $\theta$ through the free photon Hamiltonian,
\begin{equation}
    H_\theta = \int d^3x\left[\frac{e^2}{2}\Big(\boldsymbol\Pi - \frac{\theta}{4\pi^2}\mathbf B\Big)^2 + \frac{\mathbf B^2}{2e^2}\right],
\end{equation}
where $\boldsymbol\Pi$ is the momentum conjugate to $\mathbf A$.
The $\theta$-term only shifts $\boldsymbol\Pi$, and the theories at different $\theta$ are related by $H_\theta = C_\theta H_0 C_\theta^\dagger$, with $C_\theta = \exp\big(\frac{i\theta}{8\pi^2}\int A\wedge dA\big)$.
Single-photon states with helicity $h$ therefore vary as $|\gamma_h,\theta\rangle = C_\theta|\gamma_h,0\rangle$.
For these, it can be shown that
\begin{equation}
    \langle \gamma_h,\theta \vert\partial_\theta|\gamma_h,\theta\rangle = \frac{i\fineStructure}{2\pi}\,h,
\end{equation}
and the helicity term in $\nabla_\theta$ is the Berry connection that accounts for this rotation of the asymptotic states~\cite{Berry:1984jv}.
The helicity dependence of the photon Berry phase was derived in~\cite{Baggio:2017aww}.
The soft theorem thus states that a soft axion, which locally shifts $\theta$, measures the total response of the amplitude, including the variation of the states.
In the QCD context, the Berry-phase interpretation of the Wess--Zumino--Witten term was recently revisited in~\cite{Wadia:2026tea}.

\section{The soft photon theorem}\label{sec:soft-photon}

As before, $\Psi$ denotes a state in pure axion--Maxwell, with hard photons and/or axions, with all momenta taken outgoing.
Let $\mathcal A(\Psi,\gamma(q))$ be the corresponding amplitude, with an extra photon leg of momentum $q$ and polarization $\varepsilon$.
Write $F_q^{\mu\nu}=q^\mu\varepsilon^\nu-q^\nu\varepsilon^\mu$.
With $q\to0$ at fixed non-collinear direction and generic hard momenta
\begin{equation}
    \mathcal A(\Psi,\gamma(q))
    =\frac{K\alpha}{2 \pi f}\bigg[
      \sum_{\gamma_j\in\Psi}
      \frac{\varepsilon_j\cdot\tilde F_q\cdot k_j}{q\cdot k_j}
      \,\mathcal A(\Psi_{\gamma_j\to a_j})
      +\sum_{a_j\in\Psi}\sum_{h}
      \frac{p_j\cdot\tilde F_q\cdot\varepsilon_{j}^{h*}}{q\cdot p_j}
      \,\mathcal A(\Psi_{a_j\to\gamma_j^h})
    \bigg]+\mathcal O(q).
    \label{eq:soft-photon-pure}
\end{equation}
In the first term the $j$th hard photon is replaced by an axion of momentum $k_j$ in the lower-point amplitude $\mathcal A(\Psi_{\gamma_j\to\ax_j})$. 
In the second a hard axion of momentum $p_j$ is replaced by a photon of the same momentum and helicity $h=\pm1$, giving $\mathcal A(\Psi_{\ax_j\to\gamma_j^h})$.
The two terms are the amplitude counterparts of Primakoff conversion and its inverse, with the soft photon playing the role of an external electromagnetic field~\cite{Primakoff:1951iae,Raffelt:1987im}. 

Species-changing terms of this form were identified as the universal modification of the subleading soft photon theorem by $\phi F^2$ and $\phi F\wedge F$ couplings in effective field theory~\cite{Elvang:2016qvq,Laddha:2017vfh}.\footnote{In the notation of~\cite{Laddha:2017vfh}, \cref{eq:soft-photon-pure} is the term $\tilde{\mathcal S}^{(1)}$ for the coupling ${\rm Im}\,g_1=K/(16\pi^2 f)$. With charged particles present it adds to the Weinberg and Low terms~\cite{Weinberg:1965nx,Low:1958sn}; in pure axion--Maxwell theory those vanish, and it is the leading soft behavior.}
In axion--Maxwell theory without charged particles they are the leading soft behavior, and here we derive them from the anomalous Ward identity of the electric one-form symmetry, which connects them to the non-invertible symmetry.

\paragraph{Derivation.}
The anomalous conservation equation for the electric current
\begin{equation}
    d\star \Jelectric = \frac{1}{4\pi^2}\,d\ax\wedge F,
    \label{eq:ward-photon}
\end{equation}
holds inside correlation functions, up to contact terms which do not affect scattering amplitudes.
The electric current has components $\Jelectric^{\mu\nu}=F^{\mu\nu}/e^2+\Jelectric[H]^{\mu\nu}$. The higher-derivative operators contributing to $\Jelectric[H]^{\mu\nu}$ depend on the gauge field only through $F$ and therefore leave the right-hand side unchanged.
In the pure theory $dF=0$, so $d\ax\wedge F=d(\ax F)$ is a total derivative.
Taking the matrix element between the vacuum and an on-shell state $\langle \Psi \vert$, and contracting with the polarization $\varepsilon$ of the soft photon, we find
\begin{equation}
    \frac{1}{e^2}\,q_\mu\varepsilon_\nu\outBra F^{\mu\nu}(q)\rangle
    + q_\mu\varepsilon_\nu\outBra \Jelectric[H]^{\mu\nu}(q)\rangle
    = -\frac{1}{4\pi^2}\,q_\mu\varepsilon_\nu\outBra(\ax\tilde F^{\mu\nu})(q)\rangle .
    \label{eq:photon-ward-momentum}
\end{equation}

Since $F=dA$ and $q\cdot\varepsilon=0$, the transverse contraction $q_\mu\varepsilon_\nu F^{\mu\nu}(q)$ is proportional to $q^2\,\varepsilon\cdot A(q)$.
After LSZ reduction, the first term therefore gives the amplitude with one additional soft photon,
\begin{equation}
    \frac{1}{e^2}\,q_\mu\varepsilon_\nu\outBra F^{\mu\nu}(q)\rangle\xrightarrow{\;q\to0\;}-\frac{i}{e}\,\mathcal A(\Psi,\gamma(q)) ,
\end{equation}
where the factor $q^2$ removes any part of the matrix element that has no pole at $q^2=0$.

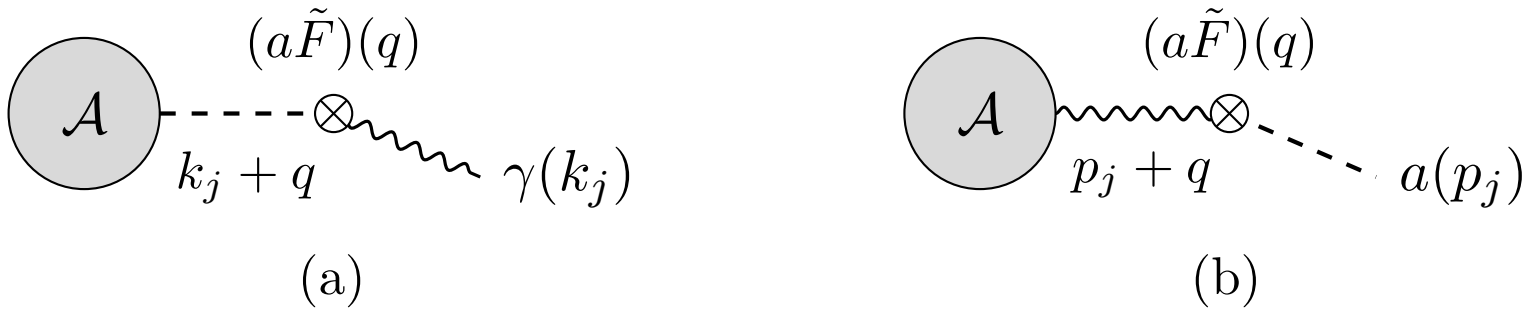
\begin{figure}[h]
\centering
\subfloat[\label{fig:photon-conversion-axion}]{%
  \begin{tikzpicture}[baseline={(0,-3pt)},font=\small,
      photon/.style={draw,decorate,decoration={snake,amplitude=1.2pt,segment length=5pt}},
      wlx/.style={font=\footnotesize},
      insertion/.style={circle,draw,fill=white,minimum size=7pt,inner sep=0pt,
        path picture={\draw (path picture bounding box.south west)--(path picture bounding box.north east)
                            (path picture bounding box.north west)--(path picture bounding box.south east);}}]
    \filldraw[fill=gray!30] (0,0) circle [radius=.5];
    \node at (0,0) {$\mathcal A$};
    \coordinate (v) at (1.65,0);
    \draw[dashed,line width=.8pt] (.5,0) -- (v);
    \node[wlx,below=3pt] at (1.07,0) {$k_j+q$};
    \draw[photon,line width=.6pt] (v) -- (2.62,-.42) node[right] {$\gamma(k_j)$};
    \node[insertion] at (v) {};
    \node[wlx,above=4pt] at (v) {$(\ax\tilde F)(q)$};
  \end{tikzpicture}}
\hspace{1.5cm}
\subfloat[\label{fig:photon-conversion-photon}]{%
  \begin{tikzpicture}[baseline={(0,-3pt)},font=\small,
      photon/.style={draw,decorate,decoration={snake,amplitude=1.2pt,segment length=5pt}},
      wlx/.style={font=\footnotesize},
      insertion/.style={circle,draw,fill=white,minimum size=7pt,inner sep=0pt,
        path picture={\draw (path picture bounding box.south west)--(path picture bounding box.north east)
                            (path picture bounding box.north west)--(path picture bounding box.south east);}}]
    \filldraw[fill=gray!30] (0,0) circle [radius=.5];
    \node at (0,0) {$\mathcal A$};
    \coordinate (v) at (1.65,0);
    \draw[photon,line width=.6pt] (.5,0) -- (v);
    \node[wlx,below=3pt] at (1.07,0) {$p_j+q$};
    \draw[dashed,line width=.8pt] (v) -- (2.62,-.42) node[right] {$\ax(p_j)$};
    \node[insertion] at (v) {};
    \node[wlx,above=4pt] at (v) {$(\ax\tilde F)(q)$};
  \end{tikzpicture}}
\caption{Insertion of $\ax\tilde F^{\mu\nu}$ on an external leg. It injects momentum $q$ in the diagram so that the internal propagators $1/(2 k_j\!\cdot\!q)$ and $1/(2 p_j\!\cdot\! q)$ are singular in the soft limit. The insertion takes place (a) on a hard photon; (b) on a hard axion.}
\label{fig:photon-conversion}
\end{figure}

Up to terms proportional to the equations of motion, all operators in $\Jelectric[H]^{\mu\nu}$ are at least cubic in the fields, e.g.\ $(F_{\rho\sigma}F^{\rho\sigma})F^{\mu\nu}$ from the Euler--Heisenberg terms, or $(\partial\ax)^2F^{\mu\nu}$.
For generic momenta, the explicit factor of $q$ could only be compensated by an external-leg pole $1/(2q\cdot k_j)$, and at tree level no cubic operator can produce such a pole.
The second term is therefore~$\mathcal O(q)$.\footnote{As for the axion, loops can generate such poles, but their residues are forward matrix elements of $\Jelectric[H]^{\mu\nu}$ between one-particle states, which vanish because the operators in $\Jelectric[H]^{\mu\nu}$ have dimension greater than three.}
On shell and as $q\to0$, \cref{eq:photon-ward-momentum} therefore gives
\begin{equation}
    \mathcal A(\Psi,\gamma(q))
    =-\frac{ie}{4\pi^2}\,q_\mu\varepsilon_\nu
      \outBra(\ax\tilde F^{\mu\nu})(q)\rangle + \mathcal O(q).
    \label{eq:photon-soft-insertion}
\end{equation}
If the matrix element on the right-hand side were regular as $q\to0$, the explicit factor of $q$ would make the soft limit vanish. 
In the absence of charged particles this is the analogue of the Adler zero for the photon, viewed as the Goldstone boson of the spontaneously broken electric one-form symmetry~\cite{Gaiotto:2014kfa}.
However, the operator $\ax\tilde F^{\mu\nu}$ is bilinear in fields, so it can be inserted on an external leg.
Inserting it attaches the soft photon through the bulk vertex $V_{\ax\gamma\gamma}$ (with one photon leg amputated). 
There are two possibilities, shown in \cref{fig:photon-conversion}.
On a hard photon of momentum $k_j$ the exchanged particle is an axion, with propagator $i/\fa^2(2 k_j\cdot q)$. 
On a hard axion of momentum $p_j$ it is a photon, with propagator $-ie^2/(2p_j\cdot q)$.
Both denominators are of order $q^{-1}$ and compensate the explicit factor of $q$.
For generic hard momenta all other insertions are regular and do not contribute to the soft limit.

In \cref{fig:photon-conversion}(a), contracting the bulk vertex with the two photon polarizations and attaching the axion propagator gives
\begin{equation}
    e^2\left(-\frac{i}{4\pi^2}\,\varepsilon_j\cdot\tilde F_q\cdot k_j\right)
    \frac{i}{\fa^2(k_j+q)^2}\,\fa
    =\frac{\fineStructure}{2 \pi \fa}
      \frac{\varepsilon_j\cdot\tilde F_q\cdot k_j}{q\cdot k_j},
\end{equation}
where the final factor $\fa$ removes the external axion normalization $1/\fa$ already included in the lower-point amplitude $\mathcal A(\Psi_{\gamma_j\to\ax_j})$, in which the photon $j$ is replaced by an axion of the same momentum.

In \cref{fig:photon-conversion}(b) the internal photon carries momentum $-(p_j+q)$ out of the vertex. Since $\tilde F_q\cdot q=0$, the contraction gives $-\tilde F_q\cdot p_j$, and the photon propagator supplies a second minus sign:
\begin{equation}
    \frac{e}{\fa}
    \left(\frac{i}{4\pi^2}(\tilde F_q\cdot p_j)^\mu\right)
    \frac{-ie^2\eta_{\mu\nu}}{(p_j+q)^2}\,\frac{1}{e}
    =\frac{\fineStructure}{2\pi\fa}
      \frac{(\tilde F_q\cdot p_j)_\nu}{q\cdot p_j}.
\end{equation}
Here $1/e$ removes the external photon normalization of the lower-point amplitude $\mathcal A(\Psi_{\ax_j\to\gamma_j})$, in which the axion $j$ is replaced by a photon.
To identify its polarization, we choose $q$ as the reference vector for the two polarizations at $p_j$, with completeness relation
\begin{equation}
    \sum_{h=\pm1}\varepsilon_{j,h}^{\mu}\varepsilon_{j,h}^{*\nu}
    =-\eta^{\mu\nu}+\frac{p_j^\mu q^\nu+q^\mu p_j^\nu}{p_j\cdot q}.
\end{equation}
Since $\tilde F_q\cdot p_j$ is orthogonal to both $p_j$ and $q$, this gives $(\tilde F_q\cdot p_j)^\mu=\sum_{h}\varepsilon_{j,h}^\mu\,(p_j\cdot\tilde F_q\cdot\varepsilon_{j,h}^{*})$, and each $\varepsilon_{j,h}$ contracts into the lower-point amplitude.

In both cases $(k_j+q)^2=2q\cdot k_j$ and $(p_j+q)^2=2q\cdot p_j$, so the products are finite, and the lower-point amplitudes may be evaluated at $q=0$ up to corrections of order $q$.
Summing the two contributions over the hard legs gives the soft photon theorem \cref{eq:soft-photon-pure}.

\section{Examples}\label{sec:examples}

We test the soft theorems of Sections~\ref{sec:soft-axion} and~\ref{sec:soft-photon} against tree-level amplitudes, computed with the Feynman rules of Appendix~\ref{app:feynman-rules}.
We contract adjacent tensors in the order written, as in $u F p=u_\mu F^{\mu\nu}p_\nu$, and $(Fp)^\mu=F^{\mu\nu}p_\nu$, and write $F_1\cdot F_2=F_1^{\mu\nu}F_{2\,\mu\nu}$ for the full contraction.

\subsection{Pure axion--Maxwell theory}\label{sec:pure-scattering}
At tree level, the bulk vertex gives $\mathcal A(\ax(p)\,\gamma_1\gamma_2) \propto \tilde F_1\cdot F_2$.
Since $\tilde F_1\cdot F_2 = F_1\cdot\tilde F_2$ and using $\tilde F_j = -ih_jF_j$, it vanishes unless both photons have the same helicity. 
In helicity basis, the amplitude with two axions and two photons is
\begin{equation}
    \mathcal A(a_1a_2\gamma_1\gamma_2) = \frac{\alpha^2}{\pi^2 \fa^2}\,h_1h_2\left[\frac{p_1F_1F_2\,p_2}{2\,p_1\cdot k_1}+\frac{p_1F_2F_1\,p_2}{2\,p_1\cdot k_2}\right] + \mathcal O(\fa^{-4}).
    \label{eq:two-axion-two-photon}
\end{equation}
As the axion $p_1$ becomes soft, each term is a photon pole multiplied by a numerator of order $p_1$. 
Indeed, with $p_2\to-(k_1+k_2)$ and $(F_1 p_1)^\mu = k_1^\mu(\varepsilon_1\cdot p_1) - \varepsilon_1^\mu(k_1\cdot p_1)$, the first numerator becomes $-(k_1\cdot p_1)\,(\varepsilon_1 F_2 k_1)$, and the pole cancels.
The second term gives the same result, so that
\begin{equation}
        \mathcal A(\ax_1\ax_2\gamma_1\gamma_2) \;\xrightarrow{\;p_1\to0\;}\;\frac{\fineStructure^2}{2 \pi^2\fa^2}\,h_1h_2\,F_1\cdot F_2 .
\end{equation}
Both this limit and the three-point amplitude are proportional to $F_1\cdot F_2$, and therefore vanish for opposite helicities.
For equal helicities $h_1 = h_2 = h$, the three-point amplitude is $\mathcal A(\ax_2\gamma_1\gamma_2) = -i\frac{\fineStructure}{2\pi\fa} h \,F_1\cdot F_2$, and using $h^2 = 1$ the soft limit of $\mathcal A(\ax_1\ax_2\gamma_1\gamma_2)$ becomes
\begin{equation}
    \frac{\fineStructure^2}{2 \pi^2\fa^2}\,F_1\cdot F_2 = i\frac{\fineStructure}{2\pi\fa} \; 2h\,\mathcal A(\ax_2\gamma_1\gamma_2),
\end{equation}
which is the soft theorem \eqref{eq:soft-axion-pure} with $h_{\rm tot} = 2h$.

To take the soft photon limit of the same amplitude~\eqref{eq:two-axion-two-photon}, set $k_1=q$ and take $q\to0$. Using $\tilde F_j=-ih_jF_j$ and momentum conservation, the term with denominator $2q\cdot p_1$ becomes
\begin{equation}
    -\frac{\alpha^2}{2 \pi^2\fa^2}
   \frac{p_1\tilde F_q\tilde F_2\,p_2}{q\cdot p_1}
   =\frac{\alpha^2}{2 \pi^2\fa^2}
   \frac{p_1\tilde F_q\tilde F_2\,p_1}{q\cdot p_1}
   +\mathcal O(q).
\end{equation}
The three-point vertex gives $-\fineStructure\,(\varepsilon_1\tilde F_2 p_1)/(\pi\fa)$ for the photon replacing $\ax_1$. Setting $\varepsilon_1=\tilde F_q p_1$ and multiplying by $\fineStructure/(2\pi\fa\,q\cdot p_1)$ reproduces the residue. Interchanging $p_1$ and $p_2$ gives the other term. Conversion of the hard photon would leave a three-axion amplitude, which vanishes at tree level.

The complementary check uses four external photons. In each channel two $\ax\gamma\gamma$ vertices are joined by an axion propagator. For the pair $(q,k_j)$ the three-point vertex gives $-i\frac{\fineStructure}{\pi \fa}\,\varepsilon_j\cdot\tilde F_q\cdot k_j$ in canonical external normalizations. Multiplication by $i/(2q\cdot k_j)$ gives the positive coefficient of the hard-photon conversion in \cref{eq:soft-photon-pure}.

\subsection{Scattering off a dyon}\label{sec:dyon-scattering}

We consider Compton scattering and axion--photon conversion on a heavy dyon.
Photon exchanges with the worldline are organized in powers of $\omega r_c$, where $\omega$ is the incoming particle energy in the dyon rest frame and $r_c=\fineStructure(Q^2+g^2)/M$ is the classical electromagnetic radius of the dyon.\footnote{For a weakly coupled 't~Hooft--Polyakov monopole of unit magnetic charge, $r_c\sim R_{\rm UV}$ and the characteristic rotor energy satisfies $E_{\rm rot}\sim\fineStructure m_W\ll \Lambda\sim R_{\rm UV}^{-1}\sim m_W\ll M\sim m_W/\fineStructure$. 
}
We work at tree level and to leading order in $\omega r_c$.
At fixed hard kinematics, $\theta$, dyon charges, and mass function, we take $f$ large and retain the first nonzero power of $\omega/f$ for each process.
For photon leg $i$, we define the charge-weighted field strengths
\begin{equation}
    \mathcal G_i = Q F_i - g\tilde F_i,\qquad \bar{\mathcal G}_i = Q\tilde F_i - g F_i,
\end{equation}
and we omit the index $i$ when there is a single photon. 

The simplest quantity we can compute in this theory is the leading-order (in $\omega = u\cdot k_1$ and in $\fa^{-1}$) Compton amplitude
\begin{equation}
        \mathcal A(\gamma_1\gamma_2\mid D) = 4\pi\fineStructure\,\frac{ u \,\mathcal G_1\mathcal G_2 \, u}{M( u\cdot k_1)^2} + \mathcal{O}(\omega, \fa^{-2}).
\end{equation}
With $g=0$, we recover the usual Compton amplitude, in the large-mass limit.
Another interesting quantity is the axion--photon conversion amplitude, catalyzed by the dyon
\begin{equation}
    \label{eq:dyon-conversion}
    \mathcal A(a(p)\,\gamma(k)\mid D) = \frac{e}{2 \pi \fa}\left[
        \alpha\,\frac{u\,\bar{\mathcal G}\,p}{p\cdot k}
        +\frac{\Omega}{M}\,\frac{u\,\mathcal G\,p}{(u\cdot p)^2}
    \right] + \mathcal O(\omega,\fa^{-3}).
\end{equation}
The first term is the Primakoff conversion on the dyon’s field~\cite{Primakoff:1951iae}, while the second, present only for a spinning rotor, is a conversion by absorption-emission.
Some higher-point amplitudes are given in full in \cref{app:more-amplitudes}.
We use them to check our soft theorems.

\paragraph{Soft axion emission in Compton scattering.}
For a non-spinning rotor ($\Omega=0$), the amplitude is
\begin{equation}
        \mathcal A(\ax(p) \,\gamma_1\gamma_2\mid D) = -\frac{2\fineStructure^2}{\fa M}\left[\frac{u\,\bar{\mathcal G}_1 \mathcal{G}_2\, u}{(u\cdot k_2)^2} + \frac{(u\cdot p)\,(p\,\bar{\mathcal G}_1\mathcal G_2 \,u) + (u\,\bar{\mathcal G}_1\,p)(p\,\mathcal G_2\, u)}{(p\cdot k_1)\,(u\cdot k_2)^2} + (1\leftrightarrow2)\right].
\end{equation}
In the limit $p \to 0$, only the first term survives and we have
\begin{equation}
        \mathcal A(\ax(p)\,\gamma_1\gamma_2\mid D) \xrightarrow{p \to 0} -\frac{2\fineStructure^2}{\fa M} \frac{u\,(\bar{\mathcal G}_1\mathcal G_2 + \bar{\mathcal G}_2\mathcal G_1)\, u}{(u \cdot k_1)^2}.
\end{equation}
Using $\mathcal G_j = (Q + ih_jg)F_j$, we obtain
\begin{equation}
    \nabla_\theta\,\mathcal G_j = -\frac{\fineStructure}{2\pi}\,\bar{\mathcal G}_j, \qquad \nabla_\theta\bar{\mathcal G}_j = \frac{\fineStructure}{2\pi}(QF_j+3g\tilde F_j).
    \label{eq:charge-weighted-derivatives}
\end{equation}
Since $\mathcal A(\gamma_1\gamma_2\mid D)$ is linear in $\mathcal G_1$ and $\mathcal G_2$, this shows that the relation above is exactly $\fa^{-1}\nabla_\theta \mathcal A(\gamma_1\gamma_2\mid D)$.
At fixed $M$, \cref{eq:rotor-axion-couplings} and $dc_1/d\theta=c_2$ give $(\partial_\theta\Omega)_M=-\chi$. Since the Compton amplitude has no hard axion, the resulting $-\chi\partial_\Omega$ term contributes only at subleading order in $\fa^{-1}$.
One can check that the $\Omega \neq 0$ case also satisfies the soft theorem.

\paragraph{Soft axion emission in axion--photon conversion.}
To test the rotor term at leading order, the amplitude must contain a hard axion.
We consider $\mathcal A(\ax_1\ax_2\gamma(k)\mid D)$ written in full in \cref{eq:amplitude-aap}, and send $p_1$ to zero to evaluate the soft limit.
At $\Omega=0$, the amplitude reduces to $\mathcal A(\Psi\mid D)=\mathcal A^{[1]}(\Psi\mid D)+\chi\mathcal A^{[\chi]}(\Psi\mid D)$, and the soft theorem predicts
\begin{equation}
        \mathcal A(\ax_1\ax_2\gamma(k)\mid D)\; \xrightarrow{\;p_1\to0\;}\;\frac{e\fineStructure^2}{4 \pi^2\fa^2}\,\frac{u\,(QF + 3g\tilde F)\, p_2}{p_2\cdot k} \;+\; \frac{e\chi}{2 \pi\fa^2 M}\,\frac{p_2\,\mathcal G\, u}{(u\cdot p_2)^2}.
\end{equation}
The first term is $\fa^{-1}\nabla_\theta$ acting on the $\alpha$ term in  \cref{eq:dyon-conversion}. 
The second is $-\frac{\chi}{\fa}\,\partial_\Omega$ acting on the $\Omega$ term.
In the soft limit energy conservation gives $u\cdot k=-u\cdot p_2$.
With some algebra one can show that
\begin{equation}
        \mathcal A^{[1]}(\Psi\mid D)\;\xrightarrow{\;p_1\to0\;}\; \frac{e\fineStructure^2}{4 \pi^2\fa^2}\,\frac{u\,(QF + 3g\tilde F)\, p_2}{p_2\cdot k},
\end{equation}
and
\begin{equation}
        \chi \mathcal A^{[\chi]}(\Psi\mid D)\; \xrightarrow{\;p_1\to0\;}\;\frac{e\chi}{2\pi\fa^2 M}\,\frac{p_2\,\mathcal G\, u}{(u\cdot p_2)^2},
\end{equation}
reproducing both terms in the soft theorem.
Again, the spinning case with $\Omega \neq 0$ can be checked to satisfy the soft theorem.

\section{Discussion}\label{sec:discussion}

In this paper we derived soft theorems for axions and photons in axion--Maxwell theory from the anomalous Ward identities of the axion-shift and electric one-form currents, which both admit non-invertible symmetry operators. 
In the pure theory, soft axion emission is proportional to the total helicity of the hard photons and violates the Adler zero whenever it is nonzero, while soft photon emission converts a hard photon into an axion or vice versa, an on-shell version of Primakoff conversion.
As a check, the axion and photon soft limits of the same four-point amplitude were shown to reproduce the respective theorems.

We also derived the soft axion theorem for scattering off a heavy dyon.
For a nonrotating dyon, the leading soft factor is proportional to the covariant derivative $\nabla_\theta$ acting on the hard amplitude.
The connection accounts for the variation of the asymptotic photon states with $\theta$, while the derivative acts on the electric charge and the couplings of the dyon.
In particular, at fixed worldline quantum numbers, the electric charge varies as $\partial_\theta Q=\qm/(2\pi)$.
Soft axion emission thus probes the same charge response that appears when the non-invertible axion-shift operator is moved across an 't~Hooft line.
As for ordinary Goldstones, the soft limit is universal, and implements the symmetry's action on the hard state. 
By shifting the dyon's charge, that action appears to be the non-invertible one.
This supports the interpretation of the axion as the Goldstone boson of a spontaneously broken non-invertible symmetry.

A natural extension is to consider soft pion emission in QCD coupled to electromagnetism in the chiral limit.
The $U(1)$-gauged Wess--Zumino--Witten term contains the $\pi^0 F\wedge F$ interaction responsible for neutral pion decay~\cite{Witten:1983tw}, whose coefficient is fixed by matching a non-invertible chiral symmetry~\cite{Choi:2022jqy}.
In axion--Maxwell theory, imposing axion periodicity in a monopole background leads to a worldline anomaly.
For the non-Abelian pion field, it would be interesting to determine how the requirement of a well-defined Wess--Zumino--Witten term constrains a general monopole worldline EFT and how those constraints manifest on shell as possible modifications of soft pion theorems.

Finally, just as scattering off a dyon probes the axion-shift symmetry through soft axion emission, scattering off an axion string could probe the electric one-form symmetry through soft photon emission.
Moving the non-invertible electric one-form symmetry operator across a string of unit winding attaches a magnetic symmetry surface to the string worldsheet~\cite{Choi:2022fgx}.
It would be interesting to understand how this action of the non-invertible symmetry on the string is reflected in the soft photon theorem.

\paragraph{Acknowledgements.}
We thank T. Daniel Brennan, Giovanni Rizi and Shu-Heng Shao for helpful discussions.
We also thank T. Daniel Brennan, Michele Del Zotto, Jaipratap Singh Grewal, Andrea Grigoletto and Giorgio Pizzolo for sharing their draft~\cite{Brennan:AsymptoticGeneralizedSymmetries} and for coordinating the submission of our papers.
J.B.D. is supported by a Four-Year Fellowship (4YF) from the University of British Columbia.
The work of N.C. is supported by the Simons
Foundation. 
Assistance on many details was provided by various AI models. 

\appendix

\section{Feynman rules}\label{app:feynman-rules}

The Feynman rules follow from the effective action \cref{eq:effective-action}. As in worldline quantum field theory~\cite{Mogull:2020sak,Wang:2022ntx}, we expand the trajectory around the straight line $\bar x(\tau)=b+u\tau$, $u^2=1$, writing $x(\tau)=\bar x(\tau)+\delta x(\tau)$, and take the background Dirac sheet $\bar\Sigma=\{\bar x(\tau)+\sigma\hat n,\ \sigma\geq0\}$, with $\hat n^2=-1$ and $u\cdot\hat n=0$.

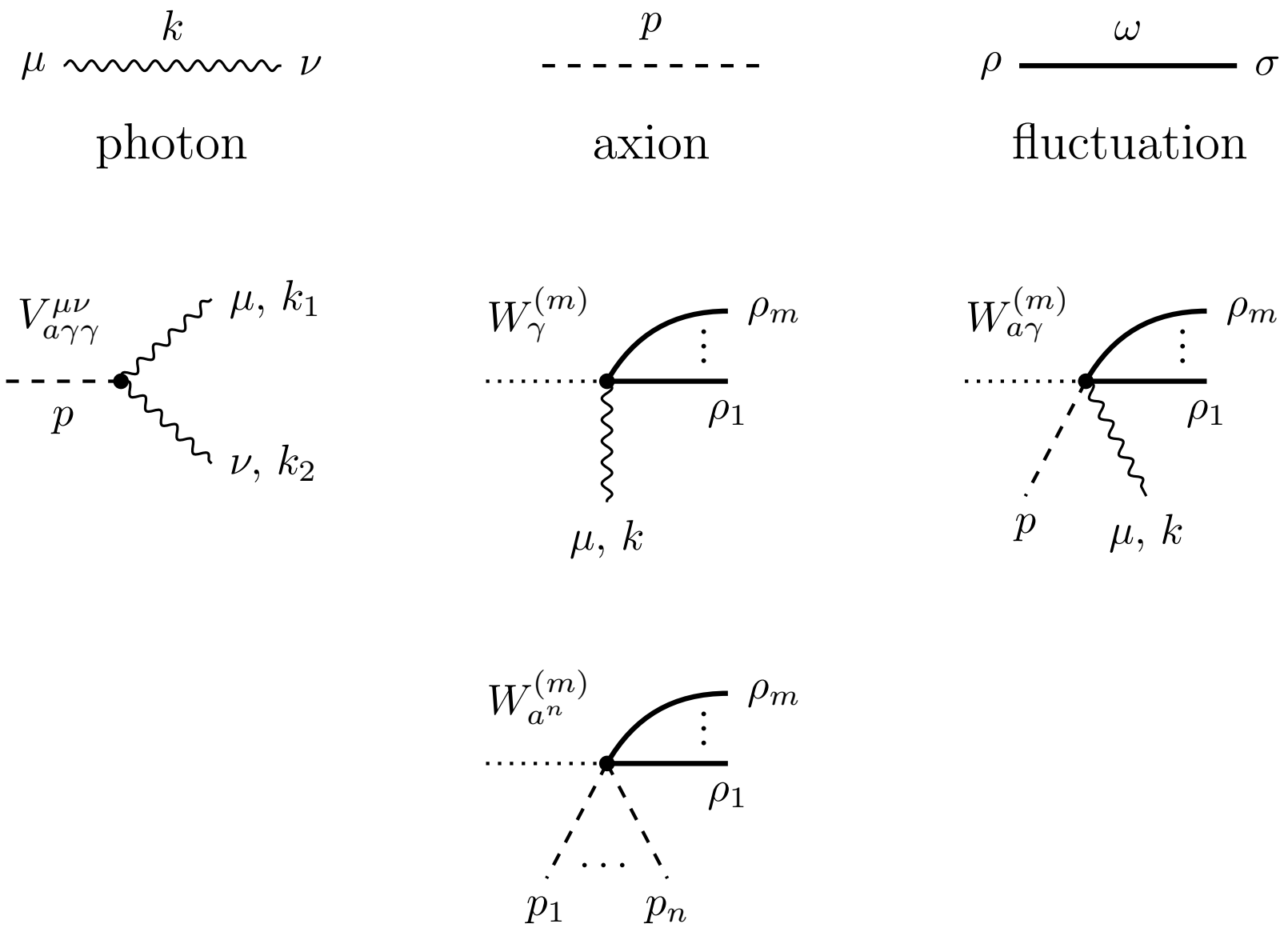
\begin{figure}[t]
\centering
\tikzset{
  photon/.style={draw,decorate,decoration={snake,amplitude=1.2pt,segment length=5pt},line width=.6pt},
  axion/.style={draw,dashed,line width=.8pt},
  worldline/.style={thick,dotted},
  fluct/.style={line width=1.2pt},
  vtx/.style={circle,fill=black,inner sep=1.3pt},
  lbl/.style={font=\footnotesize},
  fr/.style={baseline={(0,-3pt)},font=\small},
}
\renewcommand{\arraystretch}{1.3}
\begin{tabular}{c@{\hspace{1.2cm}}c@{\hspace{1.2cm}}c}
\begin{tikzpicture}[fr]
  \draw[photon] (0,0) -- (1.8,0);
  \node[lbl,left]  at (0,0)   {$\mu$};
  \node[lbl,right] at (1.8,0) {$\nu$};
  \node[lbl,above=2pt] at (.9,0) {$k$};
\end{tikzpicture}
&
\begin{tikzpicture}[fr]
  \draw[axion] (0,0) -- (1.8,0);
  \node[lbl,above=2pt] at (.9,0) {$p$};
\end{tikzpicture}
&
\begin{tikzpicture}[fr]
  \draw[fluct] (0,0) -- (1.8,0);
  \node[lbl,left]  at (0,0)   {$\rho$};
  \node[lbl,right] at (1.8,0) {$\sigma$};
  \node[lbl,above=2pt] at (.9,0) {$\omega$};
\end{tikzpicture}
\\
photon & axion & fluctuation
\\[14pt]
\begin{tikzpicture}[fr]
  \coordinate (v) at (0,0);
  \draw[axion,line width=.8pt]  (-.95,0) -- (v);
  \draw[photon,line width=.6pt] (v) -- (.75,.68);
  \draw[photon,line width=.6pt] (v) -- (.75,-.68);
  \node[lbl,below=2pt] at (-.48,0) {$p$};
  \node[lbl,right] at (.75,.68)  {$\mu,\,k_1$};
  \node[lbl,right] at (.75,-.68) {$\nu,\,k_2$};
  \node[vtx] at (v) {};
  \path (0,-1.35) (0,1.15);
  \node[anchor=south east,font=\footnotesize,inner sep=0pt] at (-.15,.30) {$V^{\mu\nu}_{\ax\gamma\gamma}$};
\end{tikzpicture}
&
\begin{tikzpicture}[fr]
  \coordinate (v) at (0,0);
  \draw[worldline] (-1.0,0) -- (0,0);
  \draw[fluct] (v) -- (1.0,0) node[lbl,below] {$\rho_1$};
  \draw[fluct] (v) to[out=60,in=180] (1.0,.58) node[lbl,right] {$\rho_m$};
  \foreach \y in {.17,.29,.41} \fill (.80,\y) circle [radius=.55pt];
  \draw[photon] (v) -- (0,-1.0) node[lbl,below] {$\mu,\,k$};
  \node[vtx] at (v) {};
  \path (0,-1.45) (0,1.0);
  \node[anchor=south east,font=\footnotesize,inner sep=0pt] at (-.12,.32) {$W^{(m)}_{\gamma}$};
\end{tikzpicture}
&
\begin{tikzpicture}[fr]
  \coordinate (v) at (0,0);
  \draw[worldline] (-1.0,0) -- (0,0);
  \draw[fluct] (v) -- (1.0,0) node[lbl,below] {$\rho_1$};
  \draw[fluct] (v) to[out=60,in=180] (1.0,.58) node[lbl,right] {$\rho_m$};
  \foreach \y in {.17,.29,.41} \fill (.80,\y) circle [radius=.55pt];
  \draw[axion]  (v) -- (-.5,-.95) node[lbl,below] {$p$};
  \draw[photon] (v) -- (.5,-.95) node[lbl,below] {$\mu,\,k$};
  \node[vtx] at (v) {};
  \path (0,-1.45) (0,1.0);
  \node[anchor=south east,font=\footnotesize,inner sep=0pt] at (-.12,.32) {$W^{(m)}_{\ax\gamma}$};
\end{tikzpicture}
\\ \noalign{\vskip 16pt}
&
\begin{tikzpicture}[fr]
  \coordinate (v) at (0,0);
  \draw[worldline] (-1.0,0) -- (0,0);
  \draw[fluct] (v) -- (1.0,0) node[lbl,below] {$\rho_1$};
  \draw[fluct] (v) to[out=60,in=180] (1.0,.58) node[lbl,right] {$\rho_m$};
  \foreach \y in {.17,.29,.41} \fill (.80,\y) circle [radius=.55pt];
  \draw[axion] (v) -- (-.5,-.95) node[lbl,below] {$p_1$};
  \draw[axion] (v) -- (.5,-.95)  node[lbl,below] {$p_n$};
  \node[lbl] at (0,-.85) {$\cdots$};
  \node[vtx] at (v) {};
  \path (0,-1.45) (0,1.0);
  \node[anchor=south east,font=\footnotesize,inner sep=0pt] at (-.12,.32) {$W^{(m)}_{\ax^n}$};
\end{tikzpicture}
&
\end{tabular}
\caption{Propagators and vertices of the effective theory. Photons are wavy lines, axions dashed lines, the background worldline is dotted, and worldline fluctuations are solid lines. Worldline vertices conserve energy along $u$ but not spatial momentum.}
\label{fig:feynman-rules}
\end{figure}

All momenta and fluctuation energies are outgoing: $\phi(x)=\int\!\frac{d^4k}{(2\pi)^4}\,e^{ik\cdot x}\phi(-k)$ for bulk fields and $\delta x(\tau)=\int\!\frac{d\omega}{2\pi}\,e^{i\omega\tau}\delta x(-\omega)$. Each vertex is $i$ times the corresponding coefficient in the action, including symmetry factors. 
External photons and axions carry factors $e$ and $1/\fa$. Bulk vertices $V$ come with $(2\pi)^4\delta^{(4)}(P)$ and worldline vertices $W$ with $e^{iP\cdot b}\,(2\pi)\delta\big(u\cdot P+\sum_i\omega_i\big)$, where $P$ is the total outgoing bulk momentum; these factors are left implicit. The propagators and vertices are summarized in \cref{fig:feynman-rules}.

The photon, axion and worldline fluctuation propagators are
\begin{equation}
\text{photon: } \frac{-i e^2 \eta_{\mu\nu}}{k^2}, \qquad
\text{axion: } \frac{i}{\fa^2 p^2}, \qquad
    \text{fluctuation: } \frac{-i\, \eta_{\rho\sigma}}{M\,\omega^2}.
\end{equation}
The factor of $e^2$ in the photon propagator reflects the geometric normalization of the gauge field $A$.

The bulk axion coupling $\frac{1}{8\pi^2}\int\ax\,dA\wedge dA$ gives
\begin{equation}
V^{\mu\nu}_{\ax \gamma \gamma}(p;k_1,k_2) = -\frac{i}{4\pi^2}\,\epsilon^{\mu\nu\alpha\beta}k_{1\alpha}k_{2\beta}.
\end{equation}

The Dirac-sheet coupling $\int_\Sigma(Q\,dA - g\star dA)$ gives a tower of vertices with one photon and $m$ fluctuations.
The tadpole and the vertex with one fluctuation are
\begin{equation}
[W_{\gamma}^{(0)}]_\mu = i\left(Q\,u_\mu - g\,\frac{\epsilon_{\mu\nu\alpha\beta}k^\nu u^\alpha \hat n^\beta}{\hat n\cdot k + i\epsilon}\right),
\qquad
    [W_{\gamma}^{(1)}]_{\mu; \rho}= -\Big[Q\big(k_\rho u_\mu + \omega\,\eta_{\mu\rho}\big) - g\,\epsilon_{\alpha\mu\rho\nu}\,k^\alpha u^\nu\Big],
\end{equation}
while the general vertex for $m \geq 1$ is
\begin{multline}
[W_{\gamma}^{(m)}]_{\mu;\rho_1\dots \rho_m} = \frac{i^{m+1}}{m}\Big\{
    \sum_{i=1}^m [Q(k_{\rho_i} u_\mu - (u \cdot k) \eta_{\rho_i \mu}) - g \epsilon_{\alpha \mu \rho_i \nu}k^\alpha u^\nu] \prod_{j\neq i} k_{\rho_j}
    \\
    + \sum_{j < i} (\omega_j - \omega_i) [Q(k_{\rho_i} \eta_{\rho_j \mu}- k_{\rho_j} \eta_{\rho_i \mu}) - g \epsilon_{\alpha \mu \rho_i \rho_j} k^\alpha] \prod_{l\neq i,j} k_{\rho_l}
\Big\}.
\end{multline}
The photon tadpole depends on the direction $\hat n_\mu$ of the Dirac sheet.
Consistency and Dirac sheet independence require that this dependence drops from physical quantities, as is the case for all the amplitudes presented in this paper.
For $g=0$ these reduce to the photon vertices of a charged worldline in scalar QED~\cite{Wang:2022ntx}.

The coupling $\frac{\qm}{2\pi}\int_\Sigma\ax\,dA$ gives vertices with one axion, one photon and $m$ fluctuations.
With $P = p+k$, the first two are
\begin{equation}
[W_{\ax\gamma}^{(0)}]_{\mu} = i\,\frac{\qm}{2\pi}\,\frac{(\hat n\cdot k)\,u_\mu - (u\cdot k)\,\hat n_\mu}{\hat n\cdot P + i\epsilon},
\qquad
[W_{\ax\gamma}^{(1)}]_{\mu;\rho} = \frac{\qm}{2\pi}\,\big[(u\cdot k)\,\eta_{\rho\mu} - k_\rho u_\mu\big].
\end{equation}
Each of them is gauge invariant, but the $m=0$ one depends on the Dirac sheet direction $\hat n$.
As for the photon tadpole, physical observables should be independent of $\hat n$.
The general vertex for $m \geq 1$ is
\begin{multline}
    [W_{\ax\gamma}^{(m)}]_{\mu;\rho_1\dots \rho_m} = i^{m+1}\,\frac{\qm}{2\pi}\,\Big\{
    u_\mu\prod_{i=1}^m P_{\rho_i}
    + \sum_{i=1}^m\Big[\omega_i\,\eta_{\mu\rho_i} - \frac1m\big(p_{\rho_i}u_\mu - (u\cdot p)\,\eta_{\rho_i\mu}\big)\Big]\prod_{j\neq i}P_{\rho_j} \\
    - \frac1m\sum_{j<i}(\omega_j - \omega_i)\big[p_{\rho_i}\eta_{\rho_j\mu} - p_{\rho_j}\eta_{\rho_i\mu}\big]\prod_{l\neq i,j}P_{\rho_l}
\Big\}.
\end{multline}

The worldline term $-\frac{1}{2M}\sum_{n\ge1}\frac{c_n}{n!}\int d\tau\,\ax^n$ gives vertices with $n$ axions and $m$ fluctuations,
\begin{equation}
    [W^{(m)}_{\ax^n}]_{\rho_1\dots\rho_m} = -\,i^{m+1}\,\frac{c_n}{2M}\prod_{i=1}^m P_{\rho_i},
    \qquad P=\sum_{j=1}^n p_j .
\end{equation}
In terms of the couplings \eqref{eq:rotor-axion-couplings}, the one- and two-axion vertices are
\begin{equation}
    [W^{(m)}_{\ax}]_{\rho_1\dots\rho_m} = i^{m+1}\,\frac{\Omega}{2\pi}\prod_{i=1}^m p_{\rho_i},
    \qquad
    [W^{(m)}_{\ax\ax}]_{\rho_1\dots\rho_m} = -\,i^{m+1}\,\frac{\chi}{2\pi}\prod_{i=1}^m (p_1+p_2)_{\rho_i}.
\end{equation}

\section{More amplitudes}\label{app:more-amplitudes}

The following dyon amplitudes use the notation and leading-order expansion of Section~\ref{sec:dyon-scattering} and the Feynman rules of Appendix~\ref{app:feynman-rules}.

    For $\Psi=(\ax(p)\,\gamma_1\gamma_2)$, the amplitude reads
\begin{equation}
        \mathcal A(\Psi\mid D) = \mathcal A^{[1]}(\Psi\mid D) + \Omega\,\mathcal A^{[\Omega]}(\Psi\mid D) + \mathcal O\big(\omega, \fa^{-3}\big),
\end{equation}
with
\begin{equation}
        \mathcal A^{[1]}(\Psi\mid D) = -\frac{2 \fineStructure^2}{\fa M}\left[\frac{ u\,\bar{\mathcal G}_1\mathcal G_2\, u}{(u\cdot k_2)^2} + \frac{(u\cdot p)\,(p\,\bar{\mathcal G}_1\mathcal G_2 u) + (u\,\bar{\mathcal G}_1\,p)(p\,\mathcal G_2 u)}{(p\cdot k_1)\,( u\cdot k_2)^2} + (1\leftrightarrow2)\right],
\end{equation}
\begin{equation}
    \begin{aligned}
        \mathcal A^{[\Omega]}(\Psi\mid D) &= \frac{2\fineStructure}{\fa M^2}\Bigg[\frac{(p\,\mathcal G_1 u)\,(p\,\mathcal G_2 u)}{(u\cdot k_1)^2\,(u\cdot k_2)^2}\\
        &\hspace{3em}{}- \left(\frac{(u\cdot p)\,(p\,\mathcal G_2\mathcal G_1 u) + (p\cdot k_2)\,(u\,\mathcal G_1\mathcal G_2 u)}{(u\cdot p)^2\,(u\cdot k_1)^2} + (1\leftrightarrow2)\right)\Bigg],
    \end{aligned}
\end{equation}
    where $(1\leftrightarrow2)$ exchanges the two photons.
    This second part vanishes when the rotor is asymptotically not spinning $\Omega=0$, the amplitude then reduces to $\mathcal A^{[1]}(\Psi\mid D)$ alone.

    For $\Psi=(\ax_1\ax_2\,\gamma(k))$, set $P_{\rm tot}=p_1+p_2+k$. The amplitude reads
\begin{equation}
        \mathcal A(\Psi\mid D) = \mathcal A^{[1]}(\Psi\mid D) + \Omega \mathcal A^{[\Omega]}(\Psi\mid D) + \Omega^2 \mathcal A^{[\Omega^2]}(\Psi\mid D) + \chi \mathcal A^{[\chi]}(\Psi\mid D) + \mathcal{O}(\omega,\fa^{-4}),
        \label{eq:amplitude-aap}
\end{equation}
with
\begin{equation}
        \mathcal A^{[1]}(\Psi\mid D) = \frac{e\fineStructure^2}{2 \pi^2\fa^2}\left[\frac{4Q\,(u F P_{\rm tot})}{P_{\rm tot}^2} - \left(\frac{(p_2 + k) \cdot P_{\rm tot}(u \mathcal G p_2) + u \cdot p_1(p_1 \mathcal G p_2)}{(p_2 \cdot k)\,P_{\rm tot}^2} + (1\leftrightarrow2) \right)\right],
\end{equation}
\begin{equation}
        \mathcal A^{[\Omega]}(\Psi\mid D) = -\,\frac{e\fineStructure}{4 \pi^2\fa^2 M}\left[\frac{p_1\cdot P_{\rm tot}(u \bar{\mathcal G} p_2) + u\cdot p_1(p_1\bar{\mathcal G} p_2)}{(u\cdot p_1)^2\,(p_2\cdot k)} + (1\leftrightarrow2)\right],
\end{equation}
\begin{equation}
           \mathcal A^{[\Omega^2]}(\Psi\mid D) = \frac{e}{4 \pi^2\fa^2 M^2}\left[\frac{k\cdot p_1(p_2\mathcal G u) + u\cdot p_1(p_2\mathcal G p_1)}{2\,(u\cdot p_1)^2(u\cdot p_2)^2} + \frac{p_1\cdot p_2(p_2\mathcal G u)}{(u\cdot p_1)^2(u\cdot k)^2} + (1\leftrightarrow2)\right],
\end{equation}
\begin{equation}
        \mathcal A^{[\chi]}(\Psi\mid D) = \frac{e}{2 \pi \fa^2 M}\,\frac{P_{\rm tot}\mathcal G u}{(u\cdot k)^2},
\end{equation}
    where $(1\leftrightarrow2)$ now exchanges the two axions.
    The coefficients $\mathcal A^{[\Omega]}(\Psi\mid D)$ and $\mathcal A^{[\Omega^2]}(\Psi\mid D)$ involve one and two axion tadpoles respectively, while $\mathcal A^{[\chi]}(\Psi\mid D)$ comes from the two-axion contact term on the worldline.
    For a non-spinning rotor, only $\mathcal A^{[1]}(\Psi\mid D)$ and $\chi\mathcal A^{[\chi]}(\Psi\mid D)$ survive.

\bibliographystyle{unsrturl}
\bibliography{references}

\begin{thebibliography}{10}

\bibitem{Goldstone:1961eq}
J.~Goldstone.
\newblock {Field Theories with Superconductor Solutions}.
\newblock {\em Nuovo Cim.}, 19:154--164, 1961.
\newblock \href {https://doi.org/10.1007/BF02812722}
  {\path{doi:10.1007/BF02812722}}.

\bibitem{Goldstone:1962es}
Jeffrey Goldstone, Abdus Salam, and Steven Weinberg.
\newblock {Broken Symmetries}.
\newblock {\em Phys. Rev.}, 127:965--970, 1962.
\newblock \href {https://doi.org/10.1103/PhysRev.127.965}
  {\path{doi:10.1103/PhysRev.127.965}}.

\bibitem{Adler:1969gk}
Stephen~L. Adler.
\newblock {Axial vector vertex in spinor electrodynamics}.
\newblock {\em Phys. Rev.}, 177:2426--2438, 1969.
\newblock \href {https://doi.org/10.1103/PhysRev.177.2426}
  {\path{doi:10.1103/PhysRev.177.2426}}.

\bibitem{Bell:1969ts}
J.~S. Bell and R.~Jackiw.
\newblock {A PCAC puzzle: $\pi^0 \to \gamma \gamma$ in the $\sigma$ model}.
\newblock {\em Nuovo Cim. A}, 60:47--61, 1969.
\newblock \href {https://doi.org/10.1007/BF02823296}
  {\path{doi:10.1007/BF02823296}}.

\bibitem{Choi:2022jqy}
Yichul Choi, Ho~Tat Lam, and Shu-Heng Shao.
\newblock {Noninvertible Global Symmetries in the Standard Model}.
\newblock {\em Phys. Rev. Lett.}, 129(16):161601, 2022.
\newblock \href {https://arxiv.org/abs/2205.05086} {\path{arXiv:2205.05086}},
  \href {https://doi.org/10.1103/PhysRevLett.129.161601}
  {\path{doi:10.1103/PhysRevLett.129.161601}}.

\bibitem{GarciaEtxebarria:2022jky}
I{\~n}aki Garc{\'\i}a~Etxebarria and Nabil Iqbal.
\newblock {A Goldstone theorem for continuous non-invertible symmetries}.
\newblock {\em JHEP}, 09:145, 2023.
\newblock \href {https://arxiv.org/abs/2211.09570} {\path{arXiv:2211.09570}},
  \href {https://doi.org/10.1007/JHEP09(2023)145}
  {\path{doi:10.1007/JHEP09(2023)145}}.

\bibitem{Schafer-Nameki:2023jdn}
Sakura Schafer-Nameki.
\newblock {ICTP lectures on (non-)invertible generalized symmetries}.
\newblock {\em Phys. Rept.}, 1063:1--55, 2024.
\newblock \href {https://arxiv.org/abs/2305.18296} {\path{arXiv:2305.18296}},
  \href {https://doi.org/10.1016/j.physrep.2024.01.007}
  {\path{doi:10.1016/j.physrep.2024.01.007}}.

\bibitem{Shao:2023gho}
Shu-Heng Shao.
\newblock {What's Done Cannot Be Undone: TASI Lectures on Non-Invertible
  Symmetries}, 8 2023.
\newblock \href {https://arxiv.org/abs/2308.00747} {\path{arXiv:2308.00747}}.

\bibitem{Aasen:2016dop}
David Aasen, Roger S.~K. Mong, and Paul Fendley.
\newblock {Topological Defects on the Lattice I: The Ising model}.
\newblock {\em J. Phys. A}, 49(35):354001, 2016.
\newblock \href {https://arxiv.org/abs/1601.07185} {\path{arXiv:1601.07185}},
  \href {https://doi.org/10.1088/1751-8113/49/35/354001}
  {\path{doi:10.1088/1751-8113/49/35/354001}}.

\bibitem{Chang:2018iay}
Chi-Ming Chang, Ying-Hsuan Lin, Shu-Heng Shao, Yifan Wang, and Xi~Yin.
\newblock {Topological Defect Lines and Renormalization Group Flows in Two
  Dimensions}.
\newblock {\em JHEP}, 01:026, 2019.
\newblock \href {https://arxiv.org/abs/1802.04445} {\path{arXiv:1802.04445}},
  \href {https://doi.org/10.1007/JHEP01(2019)026}
  {\path{doi:10.1007/JHEP01(2019)026}}.

\bibitem{Choi:2021kmx}
Yichul Choi, Clay Cordova, Po-Shen Hsin, Ho~Tat Lam, and Shu-Heng Shao.
\newblock {Noninvertible duality defects in 3+1 dimensions}.
\newblock {\em Phys. Rev. D}, 105(12):125016, 2022.
\newblock \href {https://arxiv.org/abs/2111.01139} {\path{arXiv:2111.01139}},
  \href {https://doi.org/10.1103/PhysRevD.105.125016}
  {\path{doi:10.1103/PhysRevD.105.125016}}.

\bibitem{Kaidi:2021xfk}
Justin Kaidi, Kantaro Ohmori, and Yunqin Zheng.
\newblock {Kramers-Wannier-like Duality Defects in (3+1)D Gauge Theories}.
\newblock {\em Phys. Rev. Lett.}, 128(11):111601, 2022.
\newblock \href {https://arxiv.org/abs/2111.01141} {\path{arXiv:2111.01141}},
  \href {https://doi.org/10.1103/PhysRevLett.128.111601}
  {\path{doi:10.1103/PhysRevLett.128.111601}}.

\bibitem{Cordova:2022ieu}
Clay Cordova and Kantaro Ohmori.
\newblock {Noninvertible Chiral Symmetry and Exponential Hierarchies}.
\newblock {\em Phys. Rev. X}, 13(1):011034, 2023.
\newblock \href {https://arxiv.org/abs/2205.06243} {\path{arXiv:2205.06243}},
  \href {https://doi.org/10.1103/PhysRevX.13.011034}
  {\path{doi:10.1103/PhysRevX.13.011034}}.

\bibitem{Adler:1965ga}
Stephen~L. Adler.
\newblock {Consistency conditions on the strong interactions implied by a
  partially conserved axial-vector current. II}.
\newblock {\em Phys. Rev.}, 139:B1638--B1643, 1965.
\newblock \href {https://doi.org/10.1103/PhysRev.139.B1638}
  {\path{doi:10.1103/PhysRev.139.B1638}}.

\bibitem{Low:2017mlh}
Ian Low and Zhewei Yin.
\newblock {Ward Identity and Scattering Amplitudes for Nonlinear Sigma Models}.
\newblock {\em Phys. Rev. Lett.}, 120(6):061601, 2018.
\newblock \href {https://arxiv.org/abs/1709.08639} {\path{arXiv:1709.08639}},
  \href {https://doi.org/10.1103/PhysRevLett.120.061601}
  {\path{doi:10.1103/PhysRevLett.120.061601}}.

\bibitem{Weinberg:1966gjf}
Steven Weinberg.
\newblock {Current-Commutator Theory of Multiple Pion Production}.
\newblock {\em Phys. Rev. Lett.}, 16(19):879--883, 1966.
\newblock \href {https://doi.org/10.1103/PhysRevLett.16.879}
  {\path{doi:10.1103/PhysRevLett.16.879}}.

\bibitem{Arkani-Hamed:2008owk}
Nima Arkani-Hamed, Freddy Cachazo, and Jared Kaplan.
\newblock {What is the Simplest Quantum Field Theory?}
\newblock {\em JHEP}, 09:016, 2010.
\newblock \href {https://arxiv.org/abs/0808.1446} {\path{arXiv:0808.1446}},
  \href {https://doi.org/10.1007/JHEP09(2010)016}
  {\path{doi:10.1007/JHEP09(2010)016}}.

\bibitem{Berean-Dutcher:2025ohp}
Jonah Berean-Dutcher, Maria Derda, and Julio Parra-Martinez.
\newblock {Soft theorems from higher symmetries}.
\newblock {\em JHEP}, 03:193, 2026.
\newblock \href {https://arxiv.org/abs/2505.03566} {\path{arXiv:2505.03566}},
  \href {https://doi.org/10.1007/JHEP03(2026)193}
  {\path{doi:10.1007/JHEP03(2026)193}}.

\bibitem{Wilczek:1987mv}
Frank Wilczek.
\newblock {Two Applications of Axion Electrodynamics}.
\newblock {\em Phys. Rev. Lett.}, 58:1799, 1987.
\newblock \href {https://doi.org/10.1103/PhysRevLett.58.1799}
  {\path{doi:10.1103/PhysRevLett.58.1799}}.

\bibitem{Yokokura:2022alv}
Ryo Yokokura.
\newblock {Non-invertible symmetries in axion electrodynamics}, 12 2022.
\newblock \href {https://arxiv.org/abs/2212.05001} {\path{arXiv:2212.05001}}.

\bibitem{Choi:2022fgx}
Yichul Choi, Ho~Tat Lam, and Shu-Heng Shao.
\newblock {Non-invertible Gauss law and axions}.
\newblock {\em JHEP}, 09:067, 2023.
\newblock \href {https://arxiv.org/abs/2212.04499} {\path{arXiv:2212.04499}},
  \href {https://doi.org/10.1007/JHEP09(2023)067}
  {\path{doi:10.1007/JHEP09(2023)067}}.

\bibitem{Copetti:2024rqj}
Christian Copetti, Lucia Cordova, and Shota Komatsu.
\newblock {Noninvertible Symmetries, Anomalies, and Scattering Amplitudes}.
\newblock {\em Phys. Rev. Lett.}, 133(18):181601, 2024.
\newblock \href {https://arxiv.org/abs/2403.04835} {\path{arXiv:2403.04835}},
  \href {https://doi.org/10.1103/PhysRevLett.133.181601}
  {\path{doi:10.1103/PhysRevLett.133.181601}}.

\bibitem{Copetti:2024dcz}
Christian Copetti, Lucia Cordova, and Shota Komatsu.
\newblock {S-matrix bootstrap and non-invertible symmetries}.
\newblock {\em JHEP}, 03:204, 2025.
\newblock \href {https://arxiv.org/abs/2408.13132} {\path{arXiv:2408.13132}},
  \href {https://doi.org/10.1007/JHEP03(2025)204}
  {\path{doi:10.1007/JHEP03(2025)204}}.

\bibitem{Witten:1979ey}
Edward Witten.
\newblock {Dyons of Charge e theta/2 pi}.
\newblock {\em Phys. Lett. B}, 86:283--287, 1979.
\newblock \href {https://doi.org/10.1016/0370-2693(79)90838-4}
  {\path{doi:10.1016/0370-2693(79)90838-4}}.

\bibitem{Berry:1984jv}
Michael~V. Berry.
\newblock {Quantal phase factors accompanying adiabatic changes}.
\newblock {\em Proc. Roy. Soc. Lond. A}, 392:45--57, 1984.
\newblock \href {https://doi.org/10.1098/rspa.1984.0023}
  {\path{doi:10.1098/rspa.1984.0023}}.

\bibitem{Huang:2015sla}
Yu-tin Huang and Congkao Wen.
\newblock {Soft theorems from anomalous symmetries}.
\newblock {\em JHEP}, 12:143, 2015.
\newblock \href {https://arxiv.org/abs/1509.07840} {\path{arXiv:1509.07840}},
  \href {https://doi.org/10.1007/JHEP12(2015)143}
  {\path{doi:10.1007/JHEP12(2015)143}}.

\bibitem{Cheung:2021yog}
Clifford Cheung, Andreas Helset, and Julio Parra-Martinez.
\newblock {Geometric soft theorems}.
\newblock {\em JHEP}, 04:011, 2022.
\newblock \href {https://arxiv.org/abs/2111.03045} {\path{arXiv:2111.03045}},
  \href {https://doi.org/10.1007/JHEP04(2022)011}
  {\path{doi:10.1007/JHEP04(2022)011}}.

\bibitem{Derda:2024jvo}
Maria Derda, Andreas Helset, and Julio Parra-Martinez.
\newblock {Soft scalars in effective field theory}.
\newblock {\em JHEP}, 06:133, 2024.
\newblock \href {https://arxiv.org/abs/2403.12142} {\path{arXiv:2403.12142}},
  \href {https://doi.org/10.1007/JHEP06(2024)133}
  {\path{doi:10.1007/JHEP06(2024)133}}.

\bibitem{Witten:1979vv}
Edward Witten.
\newblock {Current Algebra Theorems for the U(1) Goldstone Boson}.
\newblock {\em Nucl. Phys. B}, 156:269--283, 1979.
\newblock \href {https://doi.org/10.1016/0550-3213(79)90031-2}
  {\path{doi:10.1016/0550-3213(79)90031-2}}.

\bibitem{Hidaka:2020iaz}
Yoshimasa Hidaka, Muneto Nitta, and Ryo Yokokura.
\newblock {Higher-form symmetries and 3-group in axion electrodynamics}.
\newblock {\em Phys. Lett. B}, 808:135672, 2020.
\newblock \href {https://arxiv.org/abs/2006.12532} {\path{arXiv:2006.12532}},
  \href {https://doi.org/10.1016/j.physletb.2020.135672}
  {\path{doi:10.1016/j.physletb.2020.135672}}.

\bibitem{Brennan:2020ehu}
T.~Daniel Brennan and Clay Cordova.
\newblock {Axions, higher-groups, and emergent symmetry}.
\newblock {\em JHEP}, 02:145, 2022.
\newblock \href {https://arxiv.org/abs/2011.09600} {\path{arXiv:2011.09600}},
  \href {https://doi.org/10.1007/JHEP02(2022)145}
  {\path{doi:10.1007/JHEP02(2022)145}}.

\bibitem{Primakoff:1951iae}
H.~Primakoff.
\newblock {Photoproduction of neutral mesons in nuclear electric fields and the
  mean life of the neutral meson}.
\newblock {\em Phys. Rev.}, 81:899, 1951.
\newblock \href {https://doi.org/10.1103/PhysRev.81.899}
  {\path{doi:10.1103/PhysRev.81.899}}.

\bibitem{Sikivie:1983ip}
P.~Sikivie.
\newblock {Experimental Tests of the Invisible Axion}.
\newblock {\em Phys. Rev. Lett.}, 51:1415--1417, 1983.
\newblock [Erratum: Phys.Rev.Lett. 52, 695 (1984)].
\newblock \href {https://doi.org/10.1103/PhysRevLett.51.1415}
  {\path{doi:10.1103/PhysRevLett.51.1415}}.

\bibitem{ADMX:2018gho}
N.~Du et~al.
\newblock {A Search for Invisible Axion Dark Matter with the Axion Dark Matter
  Experiment}.
\newblock {\em Phys. Rev. Lett.}, 120(15):151301, 2018.
\newblock \href {https://arxiv.org/abs/1804.05750} {\path{arXiv:1804.05750}},
  \href {https://doi.org/10.1103/PhysRevLett.120.151301}
  {\path{doi:10.1103/PhysRevLett.120.151301}}.

\bibitem{Georgi:1986df}
Howard Georgi, David~B. Kaplan, and Lisa Randall.
\newblock {Manifesting the Invisible Axion at Low-energies}.
\newblock {\em Phys. Lett. B}, 169:73--78, 1986.
\newblock \href {https://doi.org/10.1016/0370-2693(86)90688-X}
  {\path{doi:10.1016/0370-2693(86)90688-X}}.

\bibitem{Gaiotto:2014kfa}
Davide Gaiotto, Anton Kapustin, Nathan Seiberg, and Brian Willett.
\newblock {Generalized Global Symmetries}.
\newblock {\em JHEP}, 02:172, 2015.
\newblock \href {https://arxiv.org/abs/1412.5148} {\path{arXiv:1412.5148}},
  \href {https://doi.org/10.1007/JHEP02(2015)172}
  {\path{doi:10.1007/JHEP02(2015)172}}.

\bibitem{Goldberger:2004jt}
Walter~D. Goldberger and Ira~Z. Rothstein.
\newblock {An Effective field theory of gravity for extended objects}.
\newblock {\em Phys. Rev. D}, 73:104029, 2006.
\newblock \href {https://arxiv.org/abs/hep-th/0409156}
  {\path{arXiv:hep-th/0409156}}, \href
  {https://doi.org/10.1103/PhysRevD.73.104029}
  {\path{doi:10.1103/PhysRevD.73.104029}}.

\bibitem{Mogull:2020sak}
Gustav Mogull, Jan Plefka, and Jan Steinhoff.
\newblock {Classical black hole scattering from a worldline quantum field
  theory}.
\newblock {\em JHEP}, 02:048, 2021.
\newblock \href {https://arxiv.org/abs/2010.02865} {\path{arXiv:2010.02865}},
  \href {https://doi.org/10.1007/JHEP02(2021)048}
  {\path{doi:10.1007/JHEP02(2021)048}}.

\bibitem{Manohar:2000dt}
Aneesh~V. Manohar and Mark~B. Wise.
\newblock {\em {Heavy quark physics}}, volume~10 of {\em Cambridge Monographs
  on Particle Physics, Nuclear Physics and Cosmology}.
\newblock Cambridge University Press, 2000.
\newblock \href {https://doi.org/10.1017/9781009402125}
  {\path{doi:10.1017/9781009402125}}.

\bibitem{Damgaard:2019lfh}
Poul~H. Damgaard, Kays Haddad, and Andreas Helset.
\newblock {Heavy Black Hole Effective Theory}.
\newblock {\em JHEP}, 11:070, 2019.
\newblock \href {https://arxiv.org/abs/1908.10308} {\path{arXiv:1908.10308}},
  \href {https://doi.org/10.1007/JHEP11(2019)070}
  {\path{doi:10.1007/JHEP11(2019)070}}.

\bibitem{Tizzano:2026rgr}
Luigi Tizzano.
\newblock {Comments on Symmetry Operators, Asymptotic Charges and Soft
  Theorems}, 4 2026.
\newblock \href {https://arxiv.org/abs/2604.06088} {\path{arXiv:2604.06088}}.

\bibitem{Dirac:1948um}
Paul A.~M. Dirac.
\newblock {The Theory of magnetic poles}.
\newblock {\em Phys. Rev.}, 74:817--830, 1948.
\newblock \href {https://doi.org/10.1103/PhysRev.74.817}
  {\path{doi:10.1103/PhysRev.74.817}}.

\bibitem{Shnir:2005vvi}
Yakov~M. Shnir.
\newblock {\em {Magnetic Monopoles}}.
\newblock Text and Monographs in Physics. Springer, Berlin/Heidelberg, 2005.
\newblock \href {https://doi.org/10.1007/3-540-29082-6}
  {\path{doi:10.1007/3-540-29082-6}}.

\bibitem{Fukuda:2020imw}
Hajime Fukuda and Kazuya Yonekura.
\newblock {Witten effect, anomaly inflow, and charge teleportation}.
\newblock {\em JHEP}, 01:119, 2021.
\newblock \href {https://arxiv.org/abs/2010.02221} {\path{arXiv:2010.02221}},
  \href {https://doi.org/10.1007/JHEP01(2021)119}
  {\path{doi:10.1007/JHEP01(2021)119}}.

\bibitem{Callan:1984sa}
Curtis~G. Callan, Jr. and Jeffrey~A. Harvey.
\newblock {Anomalies and Fermion Zero Modes on Strings and Domain Walls}.
\newblock {\em Nucl. Phys. B}, 250:427--436, 1985.
\newblock \href {https://doi.org/10.1016/0550-3213(85)90489-4}
  {\path{doi:10.1016/0550-3213(85)90489-4}}.

\bibitem{tHooft:1974kcl}
Gerard 't~Hooft.
\newblock {Magnetic Monopoles in Unified Gauge Theories}.
\newblock {\em Nucl. Phys. B}, 79:276--284, 1974.
\newblock \href {https://doi.org/10.1016/0550-3213(74)90486-6}
  {\path{doi:10.1016/0550-3213(74)90486-6}}.

\bibitem{Polyakov:1974ek}
Alexander~M. Polyakov.
\newblock {Particle Spectrum in Quantum Field Theory}.
\newblock {\em JETP Lett.}, 20:194--195, 1974.

\bibitem{Julia:1975ff}
B.~Julia and A.~Zee.
\newblock {Poles with Both Magnetic and Electric Charges in Nonabelian Gauge
  Theory}.
\newblock {\em Phys. Rev. D}, 11:2227--2232, 1975.
\newblock \href {https://doi.org/10.1103/PhysRevD.11.2227}
  {\path{doi:10.1103/PhysRevD.11.2227}}.

\bibitem{Tomboulis:1975qt}
E.~Tomboulis and G.~Woo.
\newblock {Soliton Quantization in Gauge Theories}.
\newblock {\em Nucl. Phys. B}, 107:221--237, 1976.
\newblock \href {https://doi.org/10.1016/0550-3213(76)90298-4}
  {\path{doi:10.1016/0550-3213(76)90298-4}}.

\bibitem{Brennan:2023tae}
T.~Daniel Brennan.
\newblock {A new solution to the Callan Rubakov effect}.
\newblock {\em JHEP}, 11:170, 2024.
\newblock \href {https://arxiv.org/abs/2309.00680} {\path{arXiv:2309.00680}},
  \href {https://doi.org/10.1007/JHEP11(2024)170}
  {\path{doi:10.1007/JHEP11(2024)170}}.

\bibitem{Fan:2021ntg}
JiJi Fan, Katherine Fraser, Matthew Reece, and John Stout.
\newblock {Axion Mass from Magnetic Monopole Loops}.
\newblock {\em Phys. Rev. Lett.}, 127(13):131602, 2021.
\newblock \href {https://arxiv.org/abs/2105.09950} {\path{arXiv:2105.09950}},
  \href {https://doi.org/10.1103/PhysRevLett.127.131602}
  {\path{doi:10.1103/PhysRevLett.127.131602}}.

\bibitem{Fischler:1983sc}
Willy Fischler and John Preskill.
\newblock {DYON - AXION DYNAMICS}.
\newblock {\em Phys. Lett. B}, 125:165--170, 1983.
\newblock \href {https://doi.org/10.1016/0370-2693(83)91260-1}
  {\path{doi:10.1016/0370-2693(83)91260-1}}.

\bibitem{Damour:1992we}
Thibault Damour and Gilles Esposito-Farese.
\newblock {Tensor multiscalar theories of gravitation}.
\newblock {\em Class. Quant. Grav.}, 9:2093--2176, 1992.
\newblock \href {https://doi.org/10.1088/0264-9381/9/9/015}
  {\path{doi:10.1088/0264-9381/9/9/015}}.

\bibitem{Kuntz:2019zef}
Adrien Kuntz, Federico Piazza, and Filippo Vernizzi.
\newblock {Effective field theory for gravitational radiation in scalar-tensor
  gravity}.
\newblock {\em JCAP}, 05:052, 2019.
\newblock \href {https://arxiv.org/abs/1902.04941} {\path{arXiv:1902.04941}},
  \href {https://doi.org/10.1088/1475-7516/2019/05/052}
  {\path{doi:10.1088/1475-7516/2019/05/052}}.

\bibitem{He:2025how}
Vincent~F. He and Julio Parra-Martinez.
\newblock {Generalized unitarity method for worldline field theory}.
\newblock {\em JHEP}, 10:267, 2026.
\newblock \href {https://arxiv.org/abs/2510.00989} {\path{arXiv:2510.00989}},
  \href {https://doi.org/10.1007/JHEP10(2026)267}
  {\path{doi:10.1007/JHEP10(2026)267}}.

\bibitem{Castet:2026gao}
Nathan Castet and Vincent~F. He.
\newblock {On-shell recursion and soft theorems for worldline quantum field
  theory}, 9 2026.
\newblock \href {https://arxiv.org/abs/2609.01714} {\path{arXiv:2609.01714}}.

\bibitem{Baggio:2017aww}
Marco Baggio, Vasilis Niarchos, and Kyriakos Papadodimas.
\newblock {Aspects of Berry phase in QFT}.
\newblock {\em JHEP}, 04:062, 2017.
\newblock \href {https://arxiv.org/abs/1701.05587} {\path{arXiv:1701.05587}},
  \href {https://doi.org/10.1007/JHEP04(2017)062}
  {\path{doi:10.1007/JHEP04(2017)062}}.

\bibitem{Wadia:2026tea}
Spenta~R. Wadia.
\newblock {Anomalies and the Berry Phase: From $π^0\toγγ$ to the geometry of
  the fermion vacuum}, 11 2026.
\newblock \href {https://arxiv.org/abs/2611.33121} {\path{arXiv:2611.33121}}.

\bibitem{Raffelt:1987im}
Georg Raffelt and Leo Stodolsky.
\newblock {Mixing of the Photon with Low Mass Particles}.
\newblock {\em Phys. Rev. D}, 37:1237, 1988.
\newblock \href {https://doi.org/10.1103/PhysRevD.37.1237}
  {\path{doi:10.1103/PhysRevD.37.1237}}.

\bibitem{Elvang:2016qvq}
Henriette Elvang, Callum R.~T. Jones, and Stephen~G. Naculich.
\newblock {Soft Photon and Graviton Theorems in Effective Field Theory}.
\newblock {\em Phys. Rev. Lett.}, 118(23):231601, 2017.
\newblock \href {https://arxiv.org/abs/1611.07534} {\path{arXiv:1611.07534}},
  \href {https://doi.org/10.1103/PhysRevLett.118.231601}
  {\path{doi:10.1103/PhysRevLett.118.231601}}.

\bibitem{Laddha:2017vfh}
Alok Laddha and Prahar Mitra.
\newblock {Asymptotic Symmetries and Subleading Soft Photon Theorem in
  Effective Field Theories}.
\newblock {\em JHEP}, 05:132, 2018.
\newblock \href {https://arxiv.org/abs/1709.03850} {\path{arXiv:1709.03850}},
  \href {https://doi.org/10.1007/JHEP05(2018)132}
  {\path{doi:10.1007/JHEP05(2018)132}}.

\bibitem{Weinberg:1965nx}
Steven Weinberg.
\newblock {Infrared photons and gravitons}.
\newblock {\em Phys. Rev.}, 140:B516--B524, 1965.
\newblock \href {https://doi.org/10.1103/PhysRev.140.B516}
  {\path{doi:10.1103/PhysRev.140.B516}}.

\bibitem{Low:1958sn}
F.~E. Low.
\newblock {Bremsstrahlung of very low-energy quanta in elementary particle
  collisions}.
\newblock {\em Phys. Rev.}, 110:974--977, 1958.
\newblock \href {https://doi.org/10.1103/PhysRev.110.974}
  {\path{doi:10.1103/PhysRev.110.974}}.

\bibitem{Witten:1983tw}
Edward Witten.
\newblock {Global Aspects of Current Algebra}.
\newblock {\em Nucl. Phys. B}, 223:422--432, 1983.
\newblock \href {https://doi.org/10.1016/0550-3213(83)90063-9}
  {\path{doi:10.1016/0550-3213(83)90063-9}}.

\bibitem{Brennan:AsymptoticGeneralizedSymmetries}
T.~Daniel Brennan, Michele Del~Zotto, Jaipratap~Singh Grewal, Andrea
  Grigoletto, and Giorgio Pizzolo.
\newblock {Asymptotic Generalized Symmetries}.
\newblock Unpublished manuscript, 2026.

\bibitem{Wang:2022ntx}
Tianheng Wang.
\newblock {Binary dynamics from worldline QFT for scalar QED}.
\newblock {\em Phys. Rev. D}, 107(8):085011, 2023.
\newblock \href {https://arxiv.org/abs/2205.15753} {\path{arXiv:2205.15753}},
  \href {https://doi.org/10.1103/PhysRevD.107.085011}
  {\path{doi:10.1103/PhysRevD.107.085011}}.

\end{thebibliography}

\end{document}